\documentclass[11pt]{article}

\usepackage[utf8]{inputenc}
\usepackage[T1]{fontenc}
\usepackage{lmodern}
\usepackage[margin=1in]{geometry}
\usepackage{booktabs}
\usepackage{tabularx}
\usepackage{array}
\usepackage{url}
\usepackage[numbers,sort&compress]{natbib}
\usepackage[affil-it]{authblk}

\usepackage{tikz}
\usetikzlibrary{positioning,arrows.meta}
\usepackage{hyperref}
\usepackage{microtype}
\usepackage{placeins}

\definecolor{gatecand}{RGB}{221,235,247}
\definecolor{gatematch}{RGB}{255,242,204}
\definecolor{gatemerge}{RGB}{248,206,204}
\definecolor{gatenone}{RGB}{237,237,237}
\definecolor{gatellm}{RGB}{226,213,240}

\hypersetup{colorlinks=true, linkcolor=black, citecolor=black, urlcolor=blue,
  pdfauthor={Edward Izgorodin, Olga Timoshina},
  pdftitle={Merge Without Measure: Entity Resolution and Deduplication in Six Agent-Memory Systems}}

\title{\textbf{Merge Without Measure}\\[2pt]
\large Entity Resolution and Deduplication in Six Agent-Memory Systems}
\author[1]{Edward Izgorodin\thanks{Corresponding author: \texttt{edward@mnemoverse.ai}.
  ORCID: \href{https://orcid.org/0009-0006-2529-4393}{0009-0006-2529-4393}.}}
\author[1]{Olga Timoshina}
\affil[1]{Mnemoverse.AI,\ Funchal, Madeira, Portugal\thanks{\url{https://mnemoverse.com}}}
\date{September 2026}

\begin{document}

\maketitle

\begin{abstract}
Six shipping agent-memory systems face the write-time identity decision that record linkage has studied since 1946; their mechanisms range from a rebuilt MinHash/LSH auto-merge pipeline to no conflict decision at all. This paper is a dated source review of the six at pinned versions, read from code, documentation, and maintainer threads. Every threshold examined is a hardcoded constant, not a value answerable to a stipulated false-link or false-non-link rate, a discipline in place since Fellegi and Sunter (1969). The systems that decide by LLM instead of threshold publish no error rate either. We introduce the Merge Accountability Criteria (MAC): does the system state an error rate for its identity decision, is a merge reversible from the system's own store, and is the threshold derived from a stated error budget. One mechanical predicate puts all six in scope. Of the sixteen applicable criterion-cells, fifteen are negative and one is partial: letta-code keeps every prior state in git but records no merge decision, a history with nothing to point at. We also examine LongMemEval's knowledge-update subset: its grading prompt accepts the superseded value alongside the new by design, and its 78 questions mix current-value with lookback questions. In a paired run of its own grader, ``store both and rank the newer first'' ties invalidation-as-deletion in aggregate (78.2\% vs.\ 80.8\%, $p=0.83$), and the tie is a cancellation: deletion wins the current-value stratum 11:0 and loses the lookback stratum 1:10, both significant. The challenge is falsifiable: name one agent-memory system at a pinnable version that publishes a false-merge rate at its threshold, or one that can reconstruct and undo a merge from its own store, or one hosted platform whose public documentation states such a rate. No memory system was run; every negative claim is scoped to the named systems, sources, and retrieval dates.
\end{abstract}

\section{Introduction}
\label{sec:intro}

Six shipping agent-memory systems, Mem0, Graphiti (the open-source engine underlying Zep), Letta, Microsoft GraphRAG, Cognee, and LangMem, read as source code at pinned versions,\footnote{Mem0 OSS 2.0.15 (\texttt{50bdaae}, 2026-08-01); Graphiti 0.29.3 (\texttt{7cf0cab}, 2026-08-01); Letta 0.16.8 (\texttt{ff19ffe}, 2026-08-01) and, after its maintainers identified that repository as the deprecated legacy server, letta-code at \texttt{a0798e0} (2026-08-25; Section~\ref{sec:letta}); GraphRAG v3.1.1 (\texttt{14a00ad}, 2026-07-18); Cognee v1.4.1 (\texttt{38eece5}, 2026-08-01); LangMem 0.0.30 (\texttt{56d8593}; last \texttt{src/} commit 2025-07-28). These systems move fast; every claim in this paper is a reading of those commits.} all confront the decision that record linkage has studied since 1946: when a new record arrives, is it the same entity or fact as one already stored, and what happens to the stored one if it is. Their mechanisms span the full range. Graphiti runs a deterministic resolution ladder ending in an LLM, over a rebuilt MinHash/LSH pipeline gated at Jaccard 0.9. Mem0 applies a cosine gate at 0.95 that links entities but never merges memories. GraphRAG matches entities by exact uppercased string equality at index time. Cognee assigns entity identity as a \texttt{uuid5} hash of a lowercased name. Letta's write path, in the legacy server and in letta-code alike, contains no contradiction check: it relies on agent-driven string edits, with letta-code's default-on reflection subagent deciding after the fact. LangMem's \texttt{put} is a blind overwrite with no entity model, while its shipped store manager has an LLM decide insert, in-place update, and opt-in delete over a top-five window. Mem0 and Cognee make no conflict decision at all. What no system provides is either of the two artifacts that made record linkage accountable. None publishes an error rate for its identity decision at its threshold. Among the systems that merge, none records which two entries were fused, so no merge is reversible from the store.

The question is not academic housekeeping. These systems are persistent stores: an agent's memory accumulates across sessions, and each write-time identity decision becomes part of the substrate every later answer is built on. The two failure modes are not symmetric. A false split keeps separate records that refer to the same entity and leaves redundancy; a false merge combines records that refer to different entities and can contaminate every fact attached to the surviving entity, which is why the entity-resolution literature prices the two errors independently \cite{menestrina2010}. The asymmetry compounds under early binding: the systems that resolve identity here bind it early, at write or index time, and a wrong early merge does not only lose information, it blocks later correct merges. Deferred re-clustering, as evidence arrives, beat baseline linkage by 15--27\% F-measure on a full patent data set \cite{li2011}. That result was obtained in batch, on schema'd data, a qualifier the streaming agent-memory setting does not enjoy.

The stack these systems rebuilt is the classical one. Their candidate windows, top-10 in Mem0, top-5 in LangMem, top-15 at a cosine floor of 0.6 in Graphiti, are blocking steps. Blocking is as old as automated linkage itself: it appears in the Fellegi--Sunter line as Standard Blocking \cite{fellegi1969,winkler1991}, it has merge/purge \cite{hernandez1995} and canopy clustering \cite{mccallum2000} as landmark methods, and it has carried dedicated metrics since the mid-2000s \cite{papadakis2020}. Their thresholded similarity matching descends from automated linkage as Newcombe and colleagues built it \cite{newcombe1959} and Fellegi and Sunter formalized it \cite{fellegi1969}. Graphiti's 3-gram shingles, MinHash, and LSH banding reproduce, in the same order, the web-scale near-duplicate stack of Broder's line \cite{broder1997,broder1997syntactic}; the parallel simhash branch chose its operating point in public \cite{charikar2002,manku2007} (Section~\ref{sec:background}). What did not transfer are the accountability conventions that stack carried. Fellegi and Sunter require the operator to stipulate the false-link rate $\mu$ and the false-non-link rate $\lambda$ first and to derive the cutoffs from them \cite{fellegi1969}, a discipline still visible in Census practice two decades later \cite{winkler1991}; Dunn's original 1946 design did not merge at all, maintaining an index of where an individual's records were filed \cite{dunn1946}; and where consolidation does destroy a record, the Swoosh framework names the property that licenses the destruction \cite{benjelloun2009}. Against that tradition, the thresholds in the six systems (cosine 0.95, Jaccard 0.9, \texttt{difflib} 0.8, a cosine floor of 0.6) are constants someone typed: none is derived from a stated error budget, and none ships with a published operating point. The gap is legible in the systems' own papers, whose reference lists cite no external published work on entity resolution, record linkage, deduplication, or data fusion (Section~\ref{sec:background}).

This paper makes four contributions.
\begin{enumerate}
  \item A dated source review of the six systems at the pinned versions above, re-deriving their blocking windows, matching thresholds, and MinHash/LSH configurations from code, vendor documentation, and maintainer threads, each cited with a retrieval date.
  \item The Merge Accountability Criteria (MAC), a minimal rubric drawn from record-linkage requirements rather than invented for this paper: MAC-1, the system states a false-merge or false-split rate at its operating threshold; MAC-2, the system keeps a merge record sufficient to reconstruct which two records were fused and to undo the merge; MAC-3, the operating threshold is derived from a stipulated error budget rather than assigned as a constant. No reviewed system satisfies any criterion that applies to it, and neither does our own.
  \item An analysis of the knowledge-update subset of LongMemEval \cite{wu2025longmemeval}, 78 of its 500 questions, showing that its grading prompt scores a response correct when it carries the superseded value alongside the updated one; the instruction is in the grader itself (\texttt{get\_anscheck\_prompt} in \texttt{src/evaluation/evaluate\_qa.py}, retrieved 2026-08-03), and nothing in the benchmark inspects the store. The strategy ``store both facts and rank the newer one higher'' is therefore indistinguishable, under this grader, from correct invalidation of the old fact. We then run the 78-question paired experiment, the one execution in this paper, which exercises the reader-grader pair and no memory system. It measures 78.2\% for the degenerate policy against 80.8\% for invalidation-as-deletion, a difference the paired test cannot separate from zero, and stratifying the 78 questions shows the tie is a cancellation: deletion wins the current-value stratum (discordances 11:0, $p = 0.0010$) and loses the lookback stratum (1:10, $p = 0.0117$) (Section~\ref{sec:baseline-run}).
  \item A falsifiable challenge (Section~\ref{sec:challenge}): name one agent-memory system, installable at a pinnable version, that publishes a false-merge or false-split rate at its threshold, or that can reconstruct and undo a merge from its own store, or one hosted platform whose public documentation states such a rate.
\end{enumerate}

An earlier, informal version of this review was published as an article on the Mnemoverse documentation site;\footnote{\url{https://mnemoverse.com/docs/library/agent-memory-deduplication}, published 2026-08-03. This paper restructures that material, adds the consolidated method section, and names the rubric.} this paper is its systematized form.

The scope of these claims is deliberately narrow, and we state it here rather than in a closing caveat. This is a dated source review, not an execution benchmark: no memory system was executed, and every claim about a reviewed system rests on the pinned commits, vendor documentation, and maintainer threads cited with retrieval dates; the one execution in the paper runs the benchmark's grader, not any system under review (Section~\ref{sec:baseline-run}). Section~\ref{sec:method} states the sources, the reading dates, and the scoping of every negative claim in full, and the threats-to-validity section states what could overturn each reading. The same rubric is applied to Mnemoverse, the authors' own system, which fails it on the same terms (Section~\ref{sec:mac-self}). Finally, removing a conflict resolver one cannot verify is defensible engineering; the gap this paper documents is that no published measurement says what the removal, or the retention, costs.

\section{Background: Record Linkage and What It Required}
\label{sec:background}

Entity resolution, under the earlier names record linkage and deduplication, has a continuous literature dating from 1946. This section reviews not the algorithms of that literature, which the systems examined later in this paper have largely reconstructed, but its requirements: what a system was expected to state, measure, and preserve before it was permitted to declare two records the same. The requirements, we will argue, are what did not transfer.

Halbert L. Dunn, then Chief of the National Office of Vital Statistics of the U.S. Public Health Service, named record linkage in 1946, and his design deliberately did not merge \cite{dunn1946}. The linker's obligation stopped at the index: ``It is not necessary for him actually and physically to assemble the records of a particular individual and bind them into a volume\ldots{} the end result will be achieved if he creates a Life Records Index indicating \emph{where} all the most important records of an individual are filed'' \cite{dunn1946}. Inconsistency surfaced by the index was the product, not a failure mode: ``The accuracy of vital records would be enhanced because of inconsistencies that would show up'' \cite{dunn1946}. Death was posted against the index rather than resolved into it, a practice Dunn called death clearance. From its first appearance, the field separated asserting identity from destroying either source record.

Newcombe, Kennedy, Axford, and James automated the linkage decision in 1959, introducing the move the later theory formalized: value-specific, frequency-based weighting, log-odds ``binit'' weights computed from value frequencies \cite{newcombe1959}.\footnote{Read in the authorized reprint (``Reprinted with permission from \emph{Science}'') in the FCSM compilation \emph{Record Linkage Techniques---1985}, pp.~7--12, \url{https://nces.ed.gov/FCSM/pdf/RLT85.pdf}, retrieved 2026-09-02; the weight for a particular value is $-\log_2 p_R$, its frequency in the records (their expression 2).} Agreement on a rare value is stronger evidence of identity than agreement on a common one; the 1959 illustrations are rare birthplaces and initials, and the surname illustration Winkler and Thibaudeau later used contrasts ``Zabrinsky'' with ``Smith'' \cite{winkler1991}. The point bears directly on the systems reviewed below: a cosine similarity score carries no calibrated frequency weight, so agreement on either name can return the same number.

Fellegi and Sunter supplied the theory in 1969: a likelihood-ratio rule with three outcomes, link, possible link, and non-link, where a link asserts identity without deleting either source record \cite{fellegi1969}. The order of operations is the substance of the result. The operator stipulates two error rates first: $\mu$, the false-link rate, and $\lambda$, the false-non-link rate. The score cutoffs are then derived from the stipulated pair, not chosen directly. The optimality theorem states that, among all decision rules achieving a given $(\mu, \lambda)$, the likelihood-ratio rule minimizes the possible-link region, which is the volume of pairs deferred to clerical review.\footnote{``Clerical review'' is the later term of Census practice \cite{winkler1991}; Fellegi and Sunter's own phrase for the cost of the possible-link region is ``expensive manual linkage operations.''} Accuracy is stipulated up front; what is optimized is the human labor the stipulation costs.

Winkler and Thibaudeau's 1991 Census report shows that discipline operating on a real file \cite{winkler1991}. On the St.\ Louis test file, their 1990 matching strategy combined EM-estimated parameters, string-comparator weight adjustment, and frequency-based weights. It shrank the clerical review pile from 10,138 pairs under an ad hoc parameter guess to 146, holding the false-match rate among automatic matches at 0.002; the two weakest methods in their comparison, crude and param, exceeded that rate \cite{winkler1991}. The report is equally candid that the derivation does not run itself: the estimated $m(\cdot)$ and $u(\cdot)$ probabilities ``are never suitable for direct estimation of the cutoffs,'' so ``in practice, we determine UPPER and LOWER by reviewing a set of pairs'' (their Section 4.6) \cite{winkler1991}. What failed to transfer to the systems in this review is therefore not a formula that could have been transplanted mechanically. It is a discipline: a stated error budget, priced in clerical labor, that the cutoffs must answer to.

The classical line also specified when a merge is licensed and what a wrong one costs. Where consolidation does destroy, the Swoosh framework makes the destruction licensable rather than tacit: merge domination licenses purging a dominated record, and merge representativity, one of its four ICAR properties, guarantees that anything matching an original still matches the merged representative \cite{benjelloun2009}; what none of this machinery provides is a way back. A false merge combines records that refer to different entities; a false split keeps apart records that refer to the same one. The harms are asymmetric: a false split leaves redundant records, while a false merge can contaminate every fact attached to the surviving entity. Generalized Merge Distance prices the two error types independently for exactly that reason \cite{menestrina2010}.

Blocking, the candidate-generation stage that decides which record pairs a matcher will ever compare, was treated as a named stage with its own measurements. A pair the blocker never proposes is never classified incorrectly; it is simply never seen. Blocking has accordingly been measured separately since the mid-2000s with three named metrics \cite{papadakis2020}: Pair Completeness, the candidate set's recall against the true duplicate set; Pairs Quality, the precision of the comparisons actually made; and Reduction Ratio, measured against the quadratic baseline of $|E|(|E|-1)/2$ pairs. The survey admits the circularity involved: the metrics require the true duplicate set, which is what entity resolution exists to find, so blocking ``is typically treated as an engineering task that provides an approximate solution for the data at hand'' \cite{papadakis2020}. Canopy clustering, in 2000, made the risk non-silent by placing each record in several overlapping candidate sets \cite{mccallum2000}. Later sections treat the top-$k$ retrieval windows of the reviewed systems as blocking steps in precisely this sense.

Measurement of the merge decision itself received the same scrutiny. Bagga and Baldwin built a deliberately hard corpus: 197 \emph{New York Times} documents matching \texttt{/John.*?Smith/}, containing 35 distinct John Smiths \cite{bagga1998}. They scored the degenerate baseline that declares all 35 one person: 83\% precision at 100\% recall under the MUC metric, and 23\% precision at the same 100\% recall under B-CUBED. MUC counts links; B-CUBED counts, per entity, how polluted its cluster is. Over-merging is invisible to the first and catastrophic to the second. They ran the all-one-cluster baseline; the general test is our extrapolation of their result: run the all-one-cluster and all-singletons baselines against a proposed metric first, and reject the metric if either baseline scores well on the behavior the metric is supposed to punish.

The web-scale near-duplicate stack, the direct ancestor of the MinHash/LSH pipelines examined later, shipped with its error analysis attached. Broder defined resemblance as the Jaccard index of shingle sets, proved the MinHash estimator unbiased (his Theorem 1), and published the trade-off between sample size and accuracy \cite{broder1997}; the 30-million-document clustering over an Alta Vista crawl, computed with 40-bit Rabin fingerprints over 10-word shingles, is summarized there and reported in full in the companion Web paper \cite{broder1997syntactic}.
Charikar contributed the random-hyperplane sketch (his \S3) \cite{charikar2002}; the name SimHash was attached later by Manku, Jain, and Das Sarma, who credit Charikar's construction and chose its operating point in public: on 8 billion pages represented as 64-bit fingerprints, they sampled pairs at each Hamming distance, hand-labeled true and false positives, plotted the resulting curve, and wrote that ``Choosing $k = 3$ is reasonable because both precision and recall are near 0.75'' \cite{manku2007}. The contrast with the systems reviewed below is not one of scale. It is that these approximations shipped with an error analysis and a chosen point on a published curve.

One observation frames the rest of this paper. The 28 references of the Zep paper's January 2025 arXiv version contain no external published work whose subject is entity resolution, record linkage, deduplication, or data fusion \cite{rasmussen2025zep}; the Mem0 paper's reference list likewise contains none \cite{chhikara2025mem0}; and the 35 references of the MemGPT paper show the same absence \cite{packer2023memgpt}. All three enumerations were performed during this review and are independently checkable. We read this as an explanation rather than as negligence: the sections that follow document these systems re-deriving blocking windows, thresholded matching, and MinHash/LSH constructions, and a literature that is not cited cannot hand its conventions along. The two artifacts that made the classical stack accountable, a stated error rate at the threshold and a merge record that makes a wrong merge reversible, did not travel with the algorithms.

\section{Method}
\label{sec:method}

\subsection{Study design}
\label{sec:method-design}

This paper is a dated source review, not an execution benchmark; no reviewed system was executed, and the single exception, a grading experiment that runs no reviewed system, is scoped in Section~\ref{sec:method-notdone}. Every claim about a named system is a claim about what specific artifacts say: source code at a pinned commit, vendor documentation, maintainer issue threads, and published papers, each carrying a version, a commit hash, or a date. No behavior was measured.

The six systems examined are Mem0, Graphiti (the open-source engine underlying Zep), Letta, Microsoft GraphRAG, Cognee, and LangMem, all shipping agent-memory systems. Table~\ref{tab:pins} lists the pinned versions and commits. These systems move fast; the review is a reading of those commits, not of the projects as they stand at any later date. A finding stated below may be true at the pin and false one release later, and the scoping in Section~\ref{sec:method-scope} is written for exactly that reason.

The authors' own system, Mnemoverse, is held to the same criteria (Section~\ref{sec:mac-self}); no Mnemoverse benchmark numbers appear in this paper.

The six systems were selected because each ships a documented write-time memory pipeline with public artifacts sufficient to re-derive its identity behavior: an open-source write path at a pinnable commit, public vendor documentation, and a public issue tracker. Well-known candidates fail this bar on inspection: Zep Cloud's production write pipeline is closed commercial infrastructure layered on the separately listed Graphiti engine, with Zep Community Edition discontinued;\footnote{\url{https://github.com/getzep/zep} (``This repository is not Zep's product or service'') and \url{https://blog.getzep.com/announcing-a-new-direction-for-zeps-open-source-strategy/}, both retrieved 2026-09-01.} MemGPT no longer has a maintained write path or issue tracker of its own, its repository redirecting into Letta's;\footnote{\url{https://github.com/cpacker/MemGPT}, retrieved 2026-09-01: ``This repository now serves as a landing page for the Letta project.''} and LangGraph's \texttt{InMemoryStore}, the substrate LangMem builds on, exposes only generic \texttt{put}/\texttt{get}/\texttt{search} operations with no documented write-time identity or deduplication behavior.\footnote{\url{https://reference.langchain.com/python/langgraph.store/memory/InMemoryStore}, retrieved 2026-09-01.} Configuration coverage follows the same rule: defaults as shipped were read, and opt-in paths are reported where discovered (Cognee's \texttt{difflib} gate, Letta's git-backed blocks) rather than exhaustively enumerated.

\begin{table}[t]
\centering
\small
\begin{tabular}{l l l l}
\toprule
\textbf{System} & \textbf{Version} & \textbf{Commit} & \textbf{Read date} \\
\midrule
Mem0 (OSS) & 2.0.15 & \texttt{50bdaae} & 2026-08-01 \\
Graphiti & 0.29.3 & \texttt{7cf0cab} & 2026-08-01 \\
Letta (legacy server) & 0.16.8 & \texttt{ff19ffe} & 2026-08-01 \\
Letta (letta-code) & main & \texttt{a0798e0} & 2026-08-25 \\
GraphRAG & v3.1.1 & \texttt{14a00ad} & 2026-07-18 \\
Cognee & v1.4.1 & \texttt{38eece5} & 2026-08-01 \\
LangMem & 0.0.30 & \texttt{56d8593} & 2025-07-28\textsuperscript{a} \\
\bottomrule
\end{tabular}

\smallskip
{\footnotesize \textsuperscript{a}LangMem's pin gives the last \texttt{src/} commit date; the source was read at the pin on 2026-08-16 and its store-manager decision paths re-verified at the pin on 2026-09-01, as the companion repository's reading log records. The other entries give the date on which the pinned commit was read.}
\caption{The six systems at their pinned versions. Systems move fast; this review is a reading of these commits.}
\label{tab:pins}
\end{table}

\subsection{Sources read per system}
\label{sec:method-sources}

Four classes of sources were read for each system, where they exist.

\textbf{Source code at the pinned commit.} For each system we read the write path, the deduplication or entity-resolution modules, the default prompts that participate in merge decisions, and the storage schema for whatever the system retains about a merge. Examples of the units read include Graphiti's \texttt{dedup\_helpers.py} and \texttt{resolve\_extracted\_nodes}; Mem0's \texttt{DEFAULT\_UPDATE\_MEMORY\_PROMPT}; Letta's \texttt{BlockHistory} model and the \texttt{BlockManager} checkpoint methods in the legacy server, plus, in letta-code, the \texttt{memory} tool, the git-backed memory filesystem, and the reflection and defragmentation subagent prompts; Cognee's identity construction (\texttt{uuid5} of a lowercased name) and its Cypher write path; GraphRAG's index-time entity matching; and LangMem's store operations over LangGraph's \texttt{InMemoryStore}.

\textbf{Vendor documentation.} Including Mem0's memory-evaluation and v2-to-v3 migration pages\footnote{\url{https://docs.mem0.ai/core-concepts/memory-evaluation} and \url{https://docs.mem0.ai/migration/oss-v2-to-v3}, retrieved 2026-08-03.} and Letta's sleep-time architecture documentation.\footnote{\url{https://docs.letta.com/guides/agents/architectures/sleeptime}, retrieved 2026-08-03.}

\textbf{Maintainer issue threads and discussions}, with posting dates where the threads carry them.\footnote{Mem0: \url{https://github.com/mem0ai/mem0/issues/4896} and \url{https://github.com/mem0ai/mem0/issues/5438}. Graphiti: \url{https://github.com/getzep/graphiti/issues/467} (filed 2025-05-10; maintainer comment posted 2025-05-22), \url{https://github.com/getzep/graphiti/issues/934} (open since 2025-09-25), \url{https://github.com/getzep/graphiti/issues/1101} (open since 2025-12-10), and \url{https://github.com/getzep/graphiti/issues/1666} (filed 2026-07-18). GraphRAG: \url{https://github.com/microsoft/graphrag/discussions/778}. All retrieved 2026-08-03.} These threads supply maintainer intent (for example, that accumulation of both facts in Mem0 is by design, and that GraphRAG's entity-resolution step was removed deliberately) that code alone cannot establish.

\textbf{System papers, where they exist.} Zep, Mem0, GraphRAG, and Letta have papers \cite{rasmussen2025zep,chhikara2025mem0,edge2024graphrag,packer2023memgpt}, Letta's being MemGPT, which documents the agent-mediated memory-editing design the legacy server shipped; Cognee and LangMem do not. In addition, we read benchmark grading code: the LongMemEval~\cite{wu2025longmemeval} grader prompt for the knowledge-update category was read directly in \texttt{src/evaluation/evaluate\_qa.py} (function \texttt{get\_anscheck\_prompt}, retrieved 2026-08-03), not inferred from the paper.

\subsection{What was re-derived from code}
\label{sec:method-derived}

From the pinned code we re-derived, per system and where present:

\begin{itemize}
\item \textbf{Blocking windows}: the candidate-generation limits that decide which pairs a matcher ever compares, as top-$k$ retrieval sizes and similarity floors (Mem0 top-10; LangMem top-5; Graphiti top-15 with a cosine floor of 0.6).
\item \textbf{Matching thresholds} and the comparison functions they gate (Mem0's entity gate at cosine $\geq 0.95$; Graphiti's Jaccard $\geq 0.9$; Cognee's opt-in \texttt{difflib} cutoff at 0.8; GraphRAG's uppercased exact string equality).
\item \textbf{MinHash/LSH configuration} where present: Graphiti's \texttt{dedup\_helpers.py} pipeline of 3-gram shingles, MinHash, LSH banding, and auto-merge at Jaccard $\geq 0.9$.
\item \textbf{Write-path conflict handling}: which component, if any, decides a collision at write time, and what it falls back to (a deterministic ladder followed by an LLM in Graphiti; no conflict decision in Letta's OSS write path, in Cognee, or in LangMem's store, though LangMem's shipped store manager decides above the store, and letta-code's reflection subagent decides after the fact; Section~\ref{sec:findings}).
\item \textbf{What is stored about a merge}: whether the identity of the fused records is persisted and whether the operation is reversible from the store (for example, Graphiti computes a \texttt{uuid\_map} during node resolution and does not persist duplicate provenance to the graph; Letta's \texttt{BlockHistory} undo table has no production writer at the legacy pin, and letta-code delegates history to git and stores no merge record).
\end{itemize}

These derivations are readings of code paths and constants, not measurements of runtime behavior.

\subsection{What was not done}
\label{sec:method-notdone}

The following were explicitly not done, and no claim in this paper depends on them:

\begin{itemize}
\item No memory system was executed: none of the six was installed or run, and no code path was traced under a debugger. The single exception to the no-execution rule is scoped precisely: a 78-question paired grading experiment (Section~\ref{sec:baseline-run}) that exercises LongMemEval's grader on reader outputs we generated; it runs no system under review.
\item No memory-system benchmark was run, and no threshold was evaluated empirically; the grading experiment above is the only execution. Where benchmark numbers appear, they are quotations from the systems' own reports and are labeled as vendor self-reports.
\item The hosted platforms (Mem0 Platform, Zep Cloud, Letta Cloud) are closed. They were read from client types and public documentation only, and claims about them are scoped accordingly; for example, Mem0 Platform's Temporal Reasoning is not inspectable from source.
\item No third-party reproduction of any vendor benchmark result was attempted, and none was found among the sources reviewed, although Mem0's harness is public.\footnote{\url{https://github.com/mem0ai/memory-benchmarks}, retrieved 2026-08-03.}
\end{itemize}

\subsection{Review depth and independence}
\label{sec:method-depth}

Not all findings carry the same weight, and the difference is stated rather than averaged away. The Cognee and LangMem findings, and most of the GraphRAG findings, are single-reviewer readings with no independent corroboration. Every vendor benchmark delta quoted in this paper is a self-report by the vendor that benefits from it.

A terminological rule for reading this paper and its companion repository: a ``reviewer'' is a human author. The mechanical reading passes were performed by LLM agents directed by the first author, who checked the extracted claims against the pinned sources; the disclosure section states the tooling. The letta-code re-reading used four agent passes with different focus areas, and they share one model family, so they are cross-checks against extraction error, not independent reviewers; the companion repository's reading log records them as agent passes. Where this paper calls a finding a single-reviewer reading, it means no second human has independently verified it.

All five older primaries were read in full from open copies, and every claim this paper attributes to them was verified against the primary text: Newcombe et al.~\cite{newcombe1959} and Fellegi and Sunter~\cite{fellegi1969} in the authorized reprints (each marked ``Reprinted with permission'') of the FCSM compilation \emph{Record Linkage Techniques---1985}, hosted by the U.S. Department of Education at \url{https://nces.ed.gov/FCSM/pdf/RLT85.pdf}; Menestrina, Whang, and Garcia-Molina \cite{menestrina2010} from the open PVLDB archive; Benjelloun et al.\ \cite{benjelloun2009} from the authors' posted VLDB Journal version; and Charikar \cite{charikar2002} from the author's course-page copy.

\subsection{How negative claims are scoped}
\label{sec:method-scope}

Every negative claim in this paper, of the form ``does not publish an error rate,'' ``does not store the merge record,'' or ``has no production caller,'' is scoped three ways: to the named system, to the pinned version and commit in Table~\ref{tab:pins}, and to the sources listed in Section~\ref{sec:method-sources} with their retrieval dates. Each such claim asserts an absence of evidence in the read sources, stated as exactly that. None extends to later versions, to forks, to hosted tiers beyond what their public documentation states, or to any system outside the six.

\subsection{Companion repository}
\label{sec:method-repo}

A companion repository accompanies this paper.\footnote{\url{https://github.com/mnemoverse/merge-accountability}, verified resolving 2026-09-01.}
It contains a machine-readable version of the systems table (versions and commit hashes), the code excerpts underlying Section~\ref{sec:method-derived} with file and line references, the Merge Accountability Criteria rubric in CSV form, and a dated reading log recording when each source was read.

\section{Findings by System}
\label{sec:findings}

\begin{figure}[t]
\centering
\begin{tikzpicture}[
  font=\scriptsize,
  stage/.style={draw, rounded corners=1pt, minimum height=5.4mm, minimum width=27mm, align=center, inner sep=1.5pt},
  cand/.style={stage, fill=gatecand},
  match/.style={stage, fill=gatematch},
  merge/.style={stage, fill=gatemerge},
  none/.style={stage, fill=gatenone},
  llmdec/.style={stage, fill=gatellm},
  lane/.style={font=\scriptsize\bfseries, anchor=east},
  arr/.style={-{Stealth[length=1.6mm]}, thick},
  y=8.2mm
]
\node[font=\scriptsize\itshape] at (2.0,0.85) {candidate window};
\node[font=\scriptsize\itshape] at (5.6,0.85) {matcher};
\node[font=\scriptsize\itshape] at (9.2,0.85) {decision};
\node[font=\scriptsize\itshape] at (12.8,0.85) {fate of the loser};
\node[lane] at (0,0) {Mem0};
\node[cand]  (m1) at (2.0,0) {top-10};
\node[match] (m2) at (5.6,0) {MD5 / name /\\cosine $\geq$ 0.95};
\node[none]  (m3) at (9.2,0) {nobody\\(entity link only)};
\node[none]  (m4) at (12.8,0) {untouched:\\both stored};
\draw[arr] (m1) -- (m2); \draw[arr] (m2) -- (m3); \draw[arr] (m3) -- (m4);
\node[lane] at (0,-1) {Graphiti};
\node[cand]  (g1) at (2.0,-1) {top-15,\\floor 0.6};
\node[match] (g2) at (5.6,-1) {entropy gate $\to$\\MinHash/LSH};
\node[merge] (g3) at (9.2,-1) {Jaccard $\geq$ 0.9\\auto-merge, else LLM};
\node[merge] (g4) at (12.8,-1) {node dropped;\\edge \texttt{invalid\_at}};
\draw[arr] (g1) -- (g2); \draw[arr] (g2) -- (g3); \draw[arr] (g3) -- (g4);
\node[lane] at (0,-2) {Letta};
\node[none]  (l1) at (2.0,-2) {none};
\node[none]  (l2) at (5.6,-2) {none};
\node[llmdec]  (l3) at (9.2,-2) {the agent; then\\reflection LLM};
\node[merge] (l4) at (12.8,-2) {overwritten\\in place};
\draw[arr] (l1) -- (l2); \draw[arr] (l2) -- (l3); \draw[arr] (l3) -- (l4);
\node[lane] at (0,-3) {GraphRAG};
\node[none]  (r1) at (2.0,-3) {all extracted\\entities\\(no window)};
\node[match] (r2) at (5.6,-3) {uppercased\\string equality};
\node[merge] (r3) at (9.2,-3) {fold into one\\LLM summary};
\node[merge] (r4) at (12.8,-3) {descriptions deduped,\\sorted, undated};
\draw[arr] (r1) -- (r2); \draw[arr] (r2) -- (r3); \draw[arr] (r3) -- (r4);
\node[lane] at (0,-4) {Cognee};
\node[none]  (c1) at (2.0,-4) {n/a (keyed)};
\node[match] (c2) at (5.6,-4) {\texttt{uuid5} of\\lowercased name};
\node[merge] (c3) at (9.2,-4) {blind Cypher\\\texttt{SET}};
\node[merge] (c4) at (12.8,-4) {destroyed:\\last write wins};
\draw[arr] (c1) -- (c2); \draw[arr] (c2) -- (c3); \draw[arr] (c3) -- (c4);
\node[lane] at (0,-5) {LangMem};
\node[cand]  (n1) at (2.0,-5) {top-5\\(LLM pass)};
\node[match] (n2) at (5.6,-5) {manager's LLM\\(no score kept)};
\node[llmdec]  (n3) at (9.2,-5) {\texttt{put}: nobody;\\manager: LLM};
\node[merge] (n4) at (12.8,-5) {destroyed:\\blind overwrite};
\draw[arr] (n1) -- (n2); \draw[arr] (n2) -- (n3); \draw[arr] (n3) -- (n4);
\node[cand,  minimum width=19mm, minimum height=4mm] (lg1) at (1.4,-6.0) {candidate gate};
\node[match, minimum width=19mm, minimum height=4mm] (lg2) at (4.3,-6.0) {matching gate};
\node[merge, minimum width=19mm, minimum height=4mm] (lg3) at (7.2,-6.0) {destructive step};
\node[llmdec, minimum width=23mm, minimum height=4mm] (lg5) at (10.2,-6.0) {LLM decision, unrecorded};
\node[none,  minimum width=19mm, minimum height=4mm] (lg4) at (13.2,-6.0) {no decision};
\end{tikzpicture}
\caption{The six write paths at the pinned commits (Table~\ref{tab:pins}): what limits the candidates, what asserts identity, who decides, and what happens to the losing record. Colors mark gate types; red marks steps that destroy or overwrite information; lavender marks decisions made by an LLM and left unrecorded. No lane publishes an error rate for its gate, and no lane writes a merge record (Table~\ref{tab:mac}).}
\label{fig:writepaths}
\end{figure}
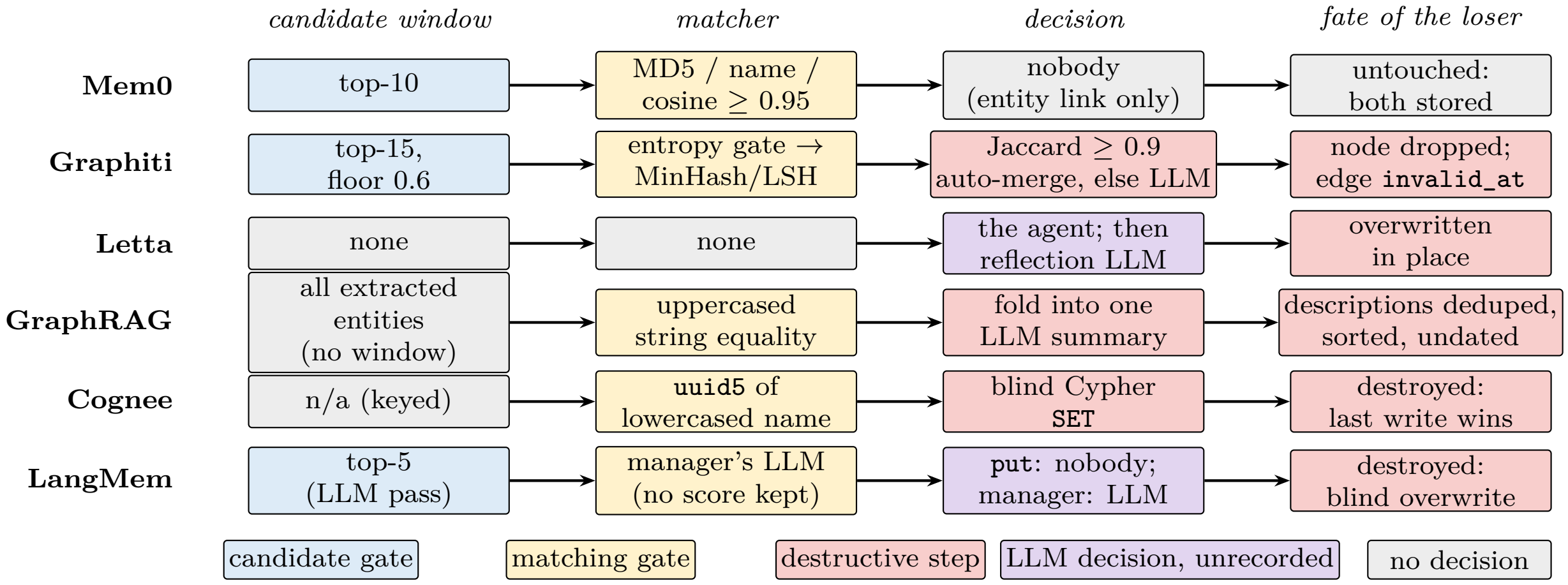

This section reports, for each of the six systems, the answers to the same five questions in the same order: (1) what blocking window limits which record pairs are ever compared; (2) what matching threshold and algorithm decide whether two records are the same; (3) who decides a conflict, and when; (4) what happens to the losing record; and (5) what the system publishes and stores about the decision, including whether a merge is reversible from the system's own store. All findings are readings of the pinned sources (Section~\ref{sec:method}), at the pinned commits in Table~\ref{tab:pins}; no reviewed system was executed. Figure~\ref{fig:writepaths} draws the six write paths; Table~\ref{tab:overview} summarizes the write-time behavior; the subsections give the evidence.

We use \emph{blocking} in the record-linkage sense: the candidate-generation stage that decides which pairs a matcher will ever compare~\cite{papadakis2020}. The top-$k$ retrieval windows below are blocking steps under that definition, and none of the six systems reports Pair Completeness, Pairs Quality, or Reduction Ratio for its window.

\begin{table}[t]
\centering
\small
\begin{tabularx}{\textwidth}{@{}l >{\raggedright\arraybackslash}X >{\raggedright\arraybackslash}X >{\raggedright\arraybackslash}X@{}}
\toprule
\textbf{System} & \textbf{Who decides, and when} & \textbf{Fate of the old item} & \textbf{Entity resolution} \\
\midrule
Mem0 (OSS) & Nobody, for conflicts. At write: MD5 hash, a prompt line, entity gate at cosine $\geq 0.95$ & Untouched; both facts stored. \texttt{update()} and \texttt{delete()} are off the \texttt{add()} path & Partial: exact name, else cosine $\geq 0.95$. Links entities; never merges memories \\
\addlinespace
Graphiti (OSS) & Deterministic ladder, then LLM; for contradictions an LLM nominates and a rule of roughly thirty lines decides & Edges never deleted (\texttt{invalid\_at} set); losing node never persisted; \texttt{summary} overwritten & The most developed identity pipeline of the six: top-15 name embedding at floor 0.6, entropy gate, MinHash/LSH Jaccard $\geq 0.9$, then LLM \\
\addlinespace
Letta & The agent, via string-edit tools, plus a background agent: sleep-time every 5 turns in the legacy server, reflection every 25 assistant steps in letta-code & Overwritten in place; git keeps every prior state (opt-in in the legacy server, default in letta-code); no merge record; no dedicated revert & None in either implementation \\
\addlinespace
GraphRAG & Exact uppercased string match at index time; conflicts get one prompt sentence & New LLM summary; descriptions arrive alphabetically sorted, undated & No. The paper reports ``exact string matching for entity matching'' \\
\addlinespace
Cognee & Nobody. Identity is \texttt{uuid5} of a lowercased name; storage is a blind Cypher \texttt{SET} & Destroyed. First description wins in a run; last write wins across runs & No by default; opt-in \texttt{difflib} at cutoff 0.8 \\
\addlinespace
LangMem & In the write path nobody (\texttt{put} is a blind overwrite); in the shipped store manager, an LLM over a top-5 window deciding in-place updates and opt-in deletes & Destroyed; LangGraph's \texttt{InMemoryStore} resets \texttt{created\_at} & None recorded \\
\bottomrule
\end{tabularx}
\caption{Write-time conflict handling and entity resolution in six agent-memory systems, as read at the pinned commits. No reviewed system was executed; entries restate code paths, vendor documentation, and maintainer threads read on the dates given in the text.}
\label{tab:overview}
\end{table}

\subsection{Mem0}
\label{sec:findings-mem0}

\paragraph{Blocking window.} The write-time decision operates over a top-10 retrieval window. No recall figure for the window is published.

\paragraph{Matching threshold and algorithm.} Three mechanisms coexist at write time: an MD5 hash check for exact duplicates, a line in the extraction prompt, and an entity gate that matches on exact name or, failing that, cosine similarity of at least 0.95. The gate links entities; it never merges memories. The gate consults no entity type: type is stored but never read in the match decision, and issue mem0\#5438 argues that Apple the company and apple the fruit can therefore be fused at that threshold.\footnote{\url{https://github.com/mem0ai/mem0/issues/5438}, retrieved 2026-08-03.} That is a predicted failure mode, not an observed one.

\paragraph{Who decides a conflict, and when.} Nobody, for conflicts. \texttt{update()} and \texttt{delete()} exist in the API but are off the \texttt{add()} path. A \texttt{DEFAULT\_UPDATE\_MEMORY\_PROMPT} survives in the codebase, reachable only from tests. The \texttt{expiration\_date} field is caller-supplied and never filled by the system. The documentation states the policy directly: ``New facts are stored alongside old ones. Nothing is overwritten or deleted.''\footnote{\url{https://docs.mem0.ai/core-concepts/memory-evaluation}, retrieved 2026-08-03.} A maintainer closed issue mem0\#4896 as by-design, writing that ``[b]oth memories being stored is intentional'' and that ``the historical record has value.''\footnote{\url{https://github.com/mem0ai/mem0/issues/4896}, retrieved 2026-08-03.} The hosted Mem0 Platform documents a Temporal Reasoning capability, which is not inspectable from source and is outside what this review can verify.

\paragraph{Fate of the losing record.} There is no losing record: both facts are stored, and the earlier one is untouched.

\paragraph{What is published and stored about the decision.} No error rate is published for the 0.95 gate or the window. The same maintainer thread describes contradictions as ``connected via \texttt{linked\_memory\_ids} to the original memory,'' but a link is not a classification, and it records no relation between the facts it connects: superseded, concurrent, and contradictory read alike. Because memories are never merged, there is no merge to reverse; there is also no stored record of the identity decision itself.
\subsection{Graphiti (the open-source engine underlying Zep)}
\label{sec:findings-graphiti}

\paragraph{Blocking window.} Candidate generation retrieves the top 15 nodes by name embedding at a cosine floor of 0.6.

\paragraph{Matching threshold and algorithm.} The most developed pipeline of the six: a deterministic ladder consisting of an entropy gate, then MinHash over 3-gram shingles with LSH banding, then an automatic merge at Jaccard similarity of at least 0.9, with an LLM deciding pairs that fall below it. This is the shingle-and-MinHash construction of the web-scale near-duplicate literature~\cite{broder1997,broder1997syntactic}, in the same order; \texttt{dedup\_helpers.py} contains six unexplained constants and zero citations, and no operating point is published for any of them. Among all constants surveyed in this paper, this 0.9 is the only similarity threshold gating an automatic, destructive merge; the full taxonomy of the constants is drawn once in the cross-system observations (Section~\ref{sec:cross}).

\paragraph{Who decides a conflict, and when.} The deterministic ladder decides duplicates up to the 0.9 gate; an LLM decides below it. For contradictions, an LLM nominates \texttt{contradicted\_facts} and a rule of roughly thirty lines decides; \texttt{contradicted\_facts} drives \texttt{invalid\_at}, so a fact whose contradiction the model misses survives unsurfaced. The recommended cost path places a small model at that deciding layer: a maintainer describes a ``small model'' classifier, \texttt{gpt-4.1-nano} in Zep's implementation.\footnote{\url{https://github.com/getzep/graphiti/issues/467}, issue filed 2025-05-10, maintainer comment posted 2025-05-22; retrieved 2026-08-03.} A user-run evaluation on that model, five cases with three replicates each (15 calls), scored the stock schema 7/15 overall and 1/3 on a clear two-fact contradiction, against 14/15 for a reasoning-first variant.\footnote{\url{https://github.com/getzep/graphiti/issues/1666}, filed 2026-07-18; retrieved 2026-08-03.} That report is small, user-run, and not a benchmark of Graphiti as a whole; its asymmetry (duplicate detection held while contradiction detection collapsed) is what makes it worth noting. A separate user report describes a paraphrase that was not recognized as a restatement and was therefore classified as contradicting news, in the reporter's words: ``Duplicates are categorized as new relationships temporally replacing the older one.''\footnote{\url{https://github.com/getzep/graphiti/issues/1101}, opened 2025-12-10, no maintainer response as of retrieval; retrieved 2026-08-03.} One unconfirmed report, not a measured rate; the mechanism it describes is the reason to read it.

\paragraph{Fate of the losing record.} Edges are never deleted; invalidated edges receive an \texttt{invalid\_at} timestamp. A losing node, however, is never persisted, and the surviving entity's \texttt{summary} is overwritten.

{\sloppy
\paragraph{What is published and stored about the decision.} Graphiti computes the merge record and discards it. \texttt{add\_episode} unpacks the return of \texttt{resolve\_extracted\_nodes} as \texttt{nodes, uuid\_map, \_}, discarding the third element, the merge record; the one helper that preserves \texttt{duplicates} has zero callers; the bulk path keeps duplicate pairs in memory only, to compress UUIDs; \texttt{filter\_existing\_duplicate\_of\_edges} is called only from a test; and nothing in \texttt{graphiti\_core} creates an \texttt{IS\_DUPLICATE\_OF} edge. A false entity merge is therefore neither auditable nor reversible from the graph. The persistence path existed and shipped, and reading it at the release tags shows it never recorded the merge itself. A June 2025 pull request added \texttt{build\_duplicate\_of\_edges} to the ingestion path, and released versions 0.12.2 through 0.21.0rc5 constructed \texttt{IS\_DUPLICATE\_OF} edges; a September 2025 pull request titled ``don't save duplicate edges'' then deleted the builder and its call site, stating no rationale, and left the function that checks for existing \texttt{IS\_DUPLICATE\_OF} edges in place, with no caller outside a test.\footnote{Introduced in PR \#599, commit \texttt{e8bf81f}, 2025-06-17, first released in \texttt{graphiti-core} 0.12.2; removed in PR \#927, commit \texttt{d6d4bbd}, 2025-09-24, first release without the edge 0.21.0rc6, first stable release without it 0.21.0. The removing pull request was merged ten minutes after opening with its description template unfilled; its automated review asked twice for the rationale, and no answer was recorded. Verified in the full-history clone, at the release tags, and against PyPI release metadata and the pull-request threads, 2026-09-02.} What the shipped edge connected decides its value as a merge record, and the answer, read at the tags, is: not the merge. Through 0.17.3 the edge was built only for \emph{additional} duplicate pairs, two nodes that both remain in the graph, a duplicate assertion with nothing fused and nothing to undo; the pair actually fused, the extracted node absorbed into a stored one, produced no edge and lived only in an in-memory \texttt{uuid\_map}. From 0.17.4 the fused pair was built, but its source endpoint is the extracted node, which is never persisted, and the save Cypher \texttt{MATCH}es both endpoints, so the write silently stored nothing precisely in the merge case. In no released version did the edge carry a score, threshold, or model identifier; in none was the losing record persisted; and in none did any code read the edge back, the sole reader being an ingestion-time filter that suppresses re-creating an existing edge. An open feature request asks for exactly this surface: ``we can identify such contradictions, flag them, and alert on them\ldots{} Only the owner of the data can say what is the right thing to do.''\footnote{\url{https://github.com/getzep/graphiti/issues/934}, open since 2025-09-25; retrieved 2026-08-03.}
\par}
\subsection{Letta}
\label{sec:letta}

\paragraph{Two implementations, two pins.} Letta was read twice. The first reading, at the pin in Table~\ref{tab:pins} (letta-ai/letta 0.16.8, \texttt{ff19ffe}, 2026-08-01), is of the repository that shipped the Letta V1 server. Its maintainers had marked that repository deprecated on 2026-07-03, before our reading. The notice describes that repository as the legacy server in maintenance mode and points to letta-ai/letta-code as the current implementation.\footnote{\texttt{AGENTS.md} at letta-ai/letta commit \texttt{b76da90} (2026-07-03): ``This repository is deprecated \ldots{} the legacy Letta server \ldots{} in maintenance mode.'' The same file gained a ``Prohibited uses'' section on 2026-08-16 (commit \texttt{87fd37a}) asking that the archived branch not be used for benchmarks, academic research, or comparisons with other memory systems.} We did not register that notice at the time, and this paragraph corrects the omission. In response to our pre-submission notice, the maintainers stated that the legacy repository is outdated and not representative of Letta and named letta-code as the reference implementation for academic work.\footnote{\url{https://github.com/letta-ai/letta/issues/3431}, maintainer response of 2026-08-23.} We therefore read letta-code as well, at commit \texttt{a0798e0} (2026-08-25),\footnote{\url{https://github.com/letta-ai/letta-code}; the files read are \texttt{src/tools/impl/memory.ts}, \texttt{src/tools/impl/memory-apply-patch.ts}, \texttt{src/agent/memory-git.ts}, \texttt{src/agent/memory-filesystem.ts}, \texttt{src/agent/memory-worktree.ts}, \texttt{src/cli/subcommands/memory.ts}, \texttt{src/cli/helpers/memory-reminder.ts}, \texttt{src/settings-manager.ts}, the shipped prompts under \texttt{src/agent/prompts/} and \texttt{src/agent/subagents/builtin/}, and the memory skills under \texttt{src/skills/builtin/}; file and line references are in the companion repository.} and report both. The findings below are stated for letta-code; where the legacy server differed, the difference is noted.

\paragraph{Unit and write path.} In letta-code the memory block has become a markdown file in a per-agent git repository, the memory filesystem: a file's path under \texttt{system/} is its block label, every file carries a \texttt{description} in frontmatter enforced by a pre-commit hook, and every call of the \texttt{memory} tool is one git commit whose message is the model-supplied \texttt{reason}. Git-backed memory is the default on every backend that supports it and cannot be switched off (``MemFS cannot be disabled''); the legacy server's opt-in git-backed block manager has become the only path.

\paragraph{Blocking window.} None, in either implementation. Neither retrieves candidates for identity; there is no matcher for a blocking stage to feed. letta-code contains no similarity primitive over memory at all: no embedding, cosine, Jaccard, MinHash, or edit-distance comparison appears in the memory path.

\paragraph{Matching threshold and algorithm.} None. Memory edits are string operations performed by the agent (\texttt{str\_replace}, \texttt{insert}, \texttt{create}, \texttt{delete}, \texttt{rename}) or patches; the only duplicate check on the write path is a patch-internal guard against naming the same file twice in one patch.

\paragraph{Who decides a conflict, and when.} The agent, after the fact, through instructions. The write path validates structure (paths, frontmatter, a clean repository) and nothing about content. Duplicate and contradiction handling is delegated to prompt text. A background reflection subagent, which by default runs every 25 assistant steps,\footnote{\texttt{src/settings-manager.ts} ships \texttt{reflectionTrigger: "step-count"} with the cadence carried by the default \texttt{memoryReminderInterval: 25}, which the settings resolver maps to a 25-step trigger. The legacy server's sleep-time agent ran every 5 turns by default; its documentation assigned it ``splitting large files, merging duplicates, or restructuring the hierarchy'' (\url{https://docs.letta.com/guides/agents/architectures/sleeptime}, retrieved 2026-08-03).} is instructed: ``If new information contradicts existing memory, fix the stale entry at the source. Do not append the new version alongside the old.'' An on-demand defragmentation subagent has an explicit merge step: ``Merge when multiple files overlap \ldots{} Remove duplicates \ldots{} Delete the originals after consolidation.'' The one instruction nearest the write, in the \texttt{/remember} prompt (``Avoid duplicates - check if similar information already exists''), is advisory prose with nothing enforcing it. The legacy reading holds for letta-code, with the cadence and the substrate changed: no contradiction check in the write path, and merging delegated to a background agent.

\paragraph{Fate of the losing record.} Overwritten or deleted in place, by instruction: the reflection prompt prescribes fixing the stale entry at the source rather than appending, and the defragmentation prompt prescribes deleting the originals after consolidation. Every such change is a git commit, so the prior content survives in history.

\paragraph{What is published and stored about the decision.} Here the two implementations differ, and neither stores a merge record. The legacy server kept a \texttt{BlockHistory} table storing ``a single historical state of a Block for undo/redo functionality,'' with \texttt{checkpoint\_block\_async}, \texttt{undo\_checkpoint\_block}, and \texttt{redo\_checkpoint\_block} in \texttt{BlockManager}; nothing in \texttt{letta/} called the checkpoint writer outside tests, so the default undo stack stayed empty. letta-code has no such table, dormant or otherwise: history is delegated wholesale to git, which is live and exercised on every write. What git records is the textual delta, the \texttt{reason} string, the agent identity, and the parent commit; it does not record that two memories were judged the same. The defragmentation subagent is instructed to report a table of merges (``merged files \textrightarrow{} result, reason''), which is the merge record this paper asks for. That report is returned into the parent agent's conversation and is not written to the store: the commit reads ``chore(defrag): summary'', with files deleted, a file created, and nothing linking them. Reversibility follows the legacy pattern: the substrate exists and the mechanism does not. No dedicated memory tool, slash command, or shipped skill exposes a targeted revert (the agent retains general shell and git access), and the memory viewer and the app-server protocol expose history read-only. The single restore verb, \texttt{letta memory restore}, replaces the whole memory directory from a manually created backup; a \texttt{letta memory resolve} command is listed in the help text and not implemented. The system prompt tells the agent it ``can always inspect or revert past changes'' and supplies \texttt{git log}. Before an automatic hard reset to the remote, the abandoned local head is preserved under \texttt{refs/letta-backup/}, a reference that nothing in the repository reads. Automation and recoverability still run in opposite directions: the system that keeps every prior state is the one that never decides identity.

\subsection{GraphRAG}
\label{sec:findings-graphrag}

\paragraph{Blocking window.} No separate candidate window: the blocking key is the entity name itself. Records whose uppercased names are identical are grouped at index time.

\paragraph{Matching threshold and algorithm.} Exact uppercased string match; the paper describes ``exact string matching for entity matching''~\cite{edge2024graphrag}. There is no fuzzy stage and no threshold.

\paragraph{Who decides a conflict, and when.} Conflicts get one sentence in the summarization prompt. At index time an LLM writes a new summary over the collected entity descriptions, which arrive deduplicated and alphabetically sorted, undated, so the model sees neither temporal order nor arrival order.

\paragraph{Fate of the losing record.} Folded into the new LLM summary along with everything else attached to the name.

\paragraph{What is published and stored about the decision.} Nothing is recorded about the decision, and no error rate is published. The project previously contained an entity resolution step and removed it: a maintainer wrote in Discussion~\#778 that the associated setting was ``left over from an entity resolution step we had in the codebase but were not happy with.''\footnote{\url{https://github.com/microsoft/graphrag/discussions/778}, retrieved 2026-08-03.} The step is still absent at v3.1.1. Removing a resolver the maintainers did not trust is defensible engineering; no published measurement states what the removal cost.

\subsection{Cognee}

\paragraph{Blocking window.} None. Identity is computed rather than searched: there is no candidate-generation stage.

\paragraph{Matching threshold and algorithm.} Identity is the \texttt{uuid5} of a lowercased name (at the pinned commit, the hash input carries a class prefix, \texttt{"Entity:"} plus the lowercased name; the identity decision is still name equality); equality of that UUID is the entire matcher. An opt-in \texttt{difflib} similarity path exists with a cutoff of 0.8.

\paragraph{Who decides a conflict, and when.} Nobody. The storage layer executes a blind Cypher \texttt{SET} on the derived UUID.

\paragraph{Fate of the losing record.} Destroyed. Within a single run the first description wins; across runs the last write wins.

\paragraph{What is published and stored about the decision.} Nothing. No error rate is published for the default equality rule or the opt-in 0.8 cutoff, and no record survives of what a \texttt{SET} overwrote.

\subsection{LangMem}

\paragraph{Blocking window.} A top-5 retrieval window, over which an LLM runs.

\paragraph{Matching threshold and algorithm.} None in the write path: there is no entity model, and the store-level \texttt{put} is a blind overwrite. The shipped store manager delegates matching to an LLM over the top-five window, with no threshold and no score recorded; verified at the pin, its updates rewrite a memory in place under its original identifier (shipped on), and deletes ride an opt-in flag.

\paragraph{Who decides a conflict, and when.} In the write path, nobody: the store makes no decision and \texttt{put} overwrites blindly. In the shipped store manager, an LLM decides insert, in-place update, and opt-in delete over the top-five candidates; nothing about that decision, score, threshold, or the losing content, is recorded.

\paragraph{Fate of the losing record.} Destroyed. LangGraph's \texttt{InMemoryStore} resets \texttt{created\_at} on overwrite, so even the original timestamp of the replaced record is lost.

\paragraph{What is published and stored about the decision.} Nothing is published and nothing is stored about the decision.

\subsection{Cross-System Observations}
\label{sec:cross}

Three observations hold across the table. First, none of the six reports a collision as a typed event a caller can act on. Mem0 comes closest with \texttt{linked\_memory\_ids}, but a link is not a classification: nothing says which record lost, or on what score.

Second, none reports a confusion matrix for the deduplication decision, and none reports the quantities record linkage has attached to that decision since 1969: a false-link rate $\mu$, a false-non-link rate $\lambda$, or the size of an abstain region~\cite{fellegi1969}. Graphiti's entropy gate is a de facto abstain path, deferring low-entropy names to the LLM instead of to fuzzy similarity; the correspondence is structural, and we found no evidence of influence.

Third, the constants are not all the same kind of gate, and conflating them overstates some systems and understates others. Graphiti's 0.6 floor and top-15 window, Mem0's top-10, and LangMem's top-5 are candidate-generation gates: they decide which pairs get looked at. GraphRAG's uppercased string equality and Cognee's \texttt{difflib} 0.8 are matching gates: they decide whether two things are called the same. Graphiti's Jaccard 0.9 is the only similarity threshold that gates an automatic, destructive merge of records the system itself judged similar; GraphRAG's uppercased string equality and Cognee's \texttt{uuid5} equality also gate destruction, but under deterministic equality of the caller's own naming. An equality gate acts on an identity the writer asserted; a fuzzy threshold asserts identity on the writer's behalf. Mem0's cosine 0.95 links entities without ever merging memories, and Letta and LangMem make no identity decision in the write path; their in-scope deciders, letta-code's reflection subagent and LangMem's store manager, are LLM-mediated and hold no constant to place in this taxonomy. What every constant shares is its origin: each is a number someone typed, none is derived from a stated error budget, and none is published with an error rate.

\FloatBarrier
\section{The Merge Accountability Criteria}
\label{sec:mac}

The genealogy of the criteria below is split, and we state it rather than smooth it. The first and third criteria are inherited: record linkage has required a stipulated error rate, and cutoffs answerable to it, from Fellegi and Sunter through Census practice \cite{fellegi1969,winkler1991} (Section~\ref{sec:background}). The second criterion is not inherited, because the classical tradition never needed it in this form. Dunn's design did not merge at all, so it had no merge to record \cite{dunn1946}. The entity-resolution line that does consolidate, from merge/purge onward, licensed the \emph{purging} of dominated records rather than their recovery, and Swoosh's merge representativity guarantees that nothing matchable is lost to the matcher, not that a merge can be undone \cite{benjelloun2009}. The requirement to record which records were fused, sufficiently to reverse the fusion, comes instead from data provenance and lineage \cite{buneman2001}, and from deployed editorial practice: Wikidata records every merge in the revision histories of both items and documents the unmerge procedure.\footnote{\url{https://www.wikidata.org/wiki/Help:Merge}, retrieved 2026-08-16; the merged item becomes a redirect, and a wrong merge is canceled by restoring the pre-merge revision on both items.} In one sentence: Dunn's linkage never merged; entity resolution merged and never kept the receipt; agent memory inherited the second habit without the first's error rates. The harms of the two error types are asymmetric, which is why they are priced independently in the evaluation literature \cite{menestrina2010}.

We compress this into three criteria, the Merge Accountability Criteria (MAC):

\begin{description}
  \item[MAC-1 (stated error rate).] The system publishes a false-merge or false-split rate at its operating threshold.
  \item[MAC-2 (reversibility).] The system keeps a decision record, the identifiers of the fused records, the score and threshold (or prompt and model) that decided, and enough of the losing record to reconstruct it, and exposes an undo of the merge from its own store.
  \item[MAC-3 (threshold provenance).] The operating threshold is derived from a stipulated error budget rather than assigned as a constant.
\end{description}

The applicability predicate is stated once, mechanically: the criteria apply to any component the system ships and invokes as part of its own operation, deterministic or LLM, that maps an incoming record onto a stored one and, on that basis, overwrites, deletes, or declines to persist a record. ``The agent'' in Letta therefore means user-authored instructions and stays out of scope. The reflection subagent in letta-code, shipped and on by default, is in scope, and so is LangMem's shipped store manager, an LLM over a top-five retrieval window that updates an existing memory in place under its original identifier (shipped on) and deletes on an opt-in flag. LangMem's bare \texttt{put}, which overwrites under the caller's own key, remains an identity the caller asserted. For an LLM-mediated decision MAC-3 is n/a, there being no threshold to derive, and MAC-1 is the operative criterion. Under this predicate all six systems meet it: Mem0 (the entity gate at cosine 0.95), Graphiti (the resolution ladder ending in a destructive merge), GraphRAG (uppercased string equality folding descriptions into one summary), Cognee (\texttt{uuid5} name equality driving a blind overwrite), LangMem (the shipped store manager's LLM deciding insert, in-place update, and opt-in delete over its top-five window), and Letta through letta-code's default-on reflection subagent, whose shipped instruction is an identity-plus-supersession judgment. An n/a cell is recorded as inapplicability, not as failure. The predicate was tightened between the first circulated draft and this one, in response to review; the change moved the two LLM-mediated deciders into scope and produced more negative cells, not fewer.

The rubric is deliberately minimal, and it measures accountability, not quality: a system that published a 20\% false-merge rate at its threshold would satisfy MAC-1. Satisfying the rubric does not require the Fellegi-Sunter likelihood-ratio machinery, frequency-based weighting, parameter estimation, or a clerical review team. MAC-1 needs one measured rate at the threshold the system actually ships. MAC-2 needs one stored record: a merge that writes down its inputs before discarding one of them is reversible; a merge that does not is not. Re-deriving from retained sources is not an undo: re-extraction is nondeterministic, costs the full pipeline, and, decisively, does not identify which merge was wrong; without the decision record there is nothing to point at. MAC-3 asks for provenance, not for a particular method: any documented derivation of the constant from a stated error budget would satisfy it. Nor do the criteria indict every hardcoded constant in software: they bind when the decision is destructive, unsupervised, and persistent in a substrate later answers are built on. git's rename detection, firing at 50\% similarity by default,\footnote{\url{https://git-scm.com/docs/git-diff}, the \texttt{-M} option, retrieved 2026-09-02.} is the instructive foil: it is non-destructive and re-derivable from stored blobs, so git satisfies MAC-2 trivially, which is the point.

Table~\ref{tab:mac} applies the criteria to the six systems at the pinned commits, to the authors' own system from its public documentation, and, as a reference point showing the rubric can return a positive, to Wikidata. Of the sixteen cells where the criteria apply across the six reviewed systems, fifteen are negative and one is partial: letta-code keeps every prior state in git, with no merge record and no dedicated revert. The three criteria are related rather than independent, so the count is an inventory of absences, not sixteen independent observations. The MAC-3 column records what stands where a derivation would be: a constant. The constants do not all gate the same kind of decision; their taxonomy is drawn in Section~\ref{sec:cross}. What they share is their provenance: at the pinned commits, none is derived from a stated error budget, and none ships with a citation or a published operating point.

\begin{table}[!t]
\centering
\caption{The Merge Accountability Criteria applied to six agent-memory systems, to the authors' own system, and to two reference points, Wikidata and the 1990 Census. MAC-1: does the system publish a false-merge or false-split rate at its operating threshold? MAC-2: does it keep a decision record sufficient to undo the merge from its own store? MAC-3: is the operating threshold derived from a stipulated error budget, or assigned as a constant? \emph{n/a} marks a criterion with nothing to bind to, not a failure: an LLM-mediated decision has no threshold to derive (MAC-3), and linkage without destructive merge leaves nothing to reverse (MAC-2).}
\label{tab:mac}
\footnotesize
\begin{tabularx}{\textwidth}{@{}p{2.0cm}p{1.35cm}p{1.6cm}>{\raggedright\arraybackslash}p{3.1cm}>{\raggedright\arraybackslash}X@{}}
\toprule
 & \textbf{MAC-1} & \textbf{MAC-2} & \textbf{MAC-3} & \textbf{Nearest artifact} \\
\textbf{System} & \textit{error rate} & \textit{reversibility} & \textit{threshold provenance} & \\
\midrule
Mem0 OSS 2.0.15   & No  & No\textsuperscript{a}  & Constant (cosine 0.95) & \texttt{linked\_memory\_ids}: a link, no loser, no score \\
Graphiti 0.29.3   & No  & No                     & Constant (Jaccard 0.9; floor 0.6); LLM tier: n/a & \texttt{uuid\_map} computed, then discarded \\
GraphRAG v3.1.1   & No  & No                     & Constant (string equality) & none \\
Cognee v1.4.1     & No  & No                     & Constant (\texttt{uuid5} equality;\ \texttt{difflib} 0.8 opt-in) & none \\
Letta 0.16.8; letta-code & No & Partial\textsuperscript{b} & n/a (LLM decision; no threshold) & legacy: \texttt{BlockHistory} + undo/redo, no production writer; letta-code: every state in git, no merge record, no dedicated revert \\
LangMem 0.0.30    & No  & No & n/a (LLM decision; no threshold) & manager: LLM over top-5; in-place updates shipped on, deletes opt-in; nothing recorded \\
\midrule
Mnemoverse\textsuperscript{c} & No & No & No (none published) & documented \texttt{consolidate} step only \\
\midrule
Wikidata\textsuperscript{d}   & No & \textbf{Yes} & n/a (editorial, no threshold) & revision history; redirect; documented unmerge \\
1990 Census\textsuperscript{e} & \textbf{Yes}: 0.002 & n/a (linkage; no destructive merge) & \textbf{Yes}: cutoffs from stipulated rates & clerical review sized by the budget \\
\bottomrule
\end{tabularx}

\vspace{4pt}
\begin{minipage}{\textwidth}
\footnotesize
\emph{Note:} all cells for the six reviewed systems reflect source readings at the pinned commits in Table~\ref{tab:pins}, not execution.\\[2pt]
\textsuperscript{a}~Mem0 stores new facts alongside old ones and never merges memories (``New facts are stored alongside old ones. Nothing is overwritten or deleted,'' \url{https://docs.mem0.ai/core-concepts/memory-evaluation}, retrieved 2026-08-03), so MAC-2 is vacuous at the memory level; the entity gate at cosine 0.95 still links entities while recording no score, no threshold, and no loser, so the link decision keeps none of the record MAC-2 asks for.\\[2pt]
\textsuperscript{b}~The legacy Letta server ships undo machinery: a \texttt{BlockHistory} table with checkpoint, undo, and redo methods in \texttt{BlockManager}. At the pinned commit, nothing in the package calls the checkpoint writer outside tests, so the default undo stack stays empty. letta-code keeps every memory state in git and exposes no dedicated revert command; and what either would recover is overwrites, not merges, since the write path makes no identity decision; the reflection subagent's merges are LLM-mediated and unrecorded. Partial denotes exactly that: every prior state is recoverable, and no merge is identified.\\[2pt]
\textsuperscript{c}~This row rests on documentation alone (Section~\ref{sec:mac-self}). Mnemoverse's source is not public and cannot be pinned, so its assessment is made on a weaker evidentiary basis than the six, which were read at commits. That asymmetry runs against the authors' interest and is stated rather than smoothed.\\[2pt]
\textsuperscript{d}~Reference point, not an agent-memory system; assessed from public documentation. Merging two items writes both revision histories and redirects the loser, and a wrong merge is canceled by restoring the pre-merge revisions (\url{https://www.wikidata.org/wiki/Help:Merge}, retrieved 2026-08-16). No false-merge rate is published for the editorial merge process, and no similarity threshold exists to derive.\\[2pt]
\textsuperscript{e}~Second reference point, from the paper's own sources \cite{winkler1991}: the 1990 Census matching strategy published its false-match rate (0.002 among automatic matches on the St.\ Louis file) and set its cutoffs by clerical review against stipulated rates (their Section 4.6); it links and never destructively merges, so MAC-2 is n/a. Every criterion thus has a real positive.
\end{minipage}
\end{table}

An empty table is the finding, not a decoration of it; its \emph{n/a} cells are not failures but inapplicability, thresholds that do not exist for LLM-mediated decisions, and criteria that need a destructive merge to bite. The table asserts nothing about how often these systems merge wrongly; no such measurement exists in either direction, and that absence is precisely what the table records. Nor is the emptiness an artifact of setting the bar high, and the Wikidata row is printed to show the rubric can return a positive: a deployed system of editorial practice satisfies MAC-2 today. The cells are scoped the way the rest of this review is scoped: they report what the pinned source code, vendor documentation, and maintainer threads state, and nothing was executed to produce them.

\subsection{Applying the criteria to our own system}
\label{sec:mac-self}

Mnemoverse, the system the present authors work on, is subject to the same rubric, and its row is printed in Table~\ref{tab:mac} rather than exiled to prose. Its documented memory lifecycle names a \texttt{consolidate} step that merges similar memories into prototypes; since 2026-08-14 the same page states plainly that consolidation exists in the engine but is switched off on the hosted service, ``because it has never once completed in production and a prototype competes with its own sources for the same result slots.''\footnote{\url{https://mnemoverse.com/docs/api/overview}, retrieved 2026-08-03 and re-read 2026-09-01; the hosted-service disclosure was added to the page on 2026-08-14.} No false-merge or false-split rate is published for the step, so MAC-1 fails. The documentation names no merge record and no reversal procedure, so MAC-2 fails on the published record. No published derivation ties the step's similarity criterion to a stipulated error budget, so MAC-3 fails. The added disclosure cuts both ways, and we record both directions. A merge path documented as switched off cannot silently destroy records on the hosted service. The stated reason it is off, a prototype competing with its own unremoved sources for result slots, is an instance of this paper's subject inside our own engine: a merge whose product fights its parents because nothing recorded their supersession. Since then a neighboring artifact has shipped on the update path: the service's public API specification documents supersession chains, with the whole chain retrievable by endpoint (Section~\ref{sec:challenge}), alongside a consolidate endpoint gated behind an explicit single-worker safety flag and a write-time \texttt{supersedes} list that replaces atoms the caller names.\footnote{\url{https://core.mnemoverse.com/openapi.json}, retrieved 2026-09-02: \texttt{POST /api/v1/memory/consolidate}, described as ``Run soft consolidation behind the explicit single-worker safety gate.''} Two clarifications follow for a reader of that specification: ``switched off'' means gated behind the safety flag, not absent from the deployment, and the \texttt{supersedes} list is an identity the caller asserted, out of scope under the predicate of Section~\ref{sec:mac}. The row is unchanged: consolidation is the merge path, and it remains gated off, unrecorded, and unmeasured.
As the table's own footnote states, this row rests on documentation alone, a weaker evidentiary basis than the pinned-commit readings of the six; the asymmetry runs against the authors' interest and is disclosed rather than smoothed. We report all of this because the rubric is only usable if it is applied without exemption; a review that spares its authors' system would not be applying criteria but aiming them.

The criteria compress into four questions a builder can put to any memory system, ours included:

\begin{enumerate}
  \item What is your candidate window, and what is its recall?
  \item What is your threshold, and how was it derived?
  \item What happens to the loser?
  \item Can you undo a merge?
\end{enumerate}

The second question is MAC-3; the third and fourth are MAC-2; the error rate behind the second is what MAC-1 asks to see published. The first question, the candidate window and its recall, is the blocking measurement of Section~\ref{sec:background}; it sits deliberately outside MAC, because a blocking-induced false split is invisible to any threshold-level rate and deserves its own instrument. At the pinned commits and in the documentation reviewed here, none of the six systems answers all four. Neither, at the time of writing, does ours.

\subsection{What satisfying the criteria would look like here}
\label{sec:mac-protocol}

A fair objection to any criteria-then-audit exercise is that the criteria may be ill-posed in the domain under audit. An error rate is only defined relative to a distribution of record pairs, and agent-memory systems face open-world, per-user streams with no canonical workload; Section~\ref{sec:limits} assembles exactly the obstacles (no clerk, entities unseen at training time, a single write stream, no key). We therefore state what satisfying each criterion would concretely look like for a shipping agent-memory system, so that the challenge of Section~\ref{sec:challenge} can be answered rather than argued with.

\textbf{MAC-1.} Publish the false-merge and false-split rates (or a precision/recall pair) of the \emph{shipped} gate at the \emph{shipped} threshold on a named, released, labeled pair set. Candidate corpora exist today: the WDC Products unseen-entity split, whose seen-to-unseen degradation is exactly the relevant stressor \cite{peeters2024}, or a pair set derived from the entities of a released memory benchmark. The rate is distribution-relative and must name its corpus, exactly as the Census study's 0.002 named its file \cite{winkler1991}. That relativity is a feature of the criterion, not a loophole: a rate that names its corpus can be checked, re-run, and argued with; a constant cannot.

\textbf{MAC-2.} Persist, for every merge the system itself decides, the identifiers of the fused records, the score and threshold at decision time, and enough of the losing record to reconstruct it. This adapts why- and where-provenance \cite{buneman2001} to merges, and deployed editorial systems already practice the result: a Wikidata merge writes both revision histories and is reversible by a documented procedure (Table~\ref{tab:mac}, note d).

\textbf{MAC-3.} Document the procedure that selected the threshold against a stated error budget on the named corpus. The Census study itself is candid that the derivation does not run itself: its cutoffs were set ``by reviewing a set of pairs'' against the stipulated rate \cite{winkler1991}. A documented review-against-budget procedure therefore satisfies MAC-3; a bare constant does not.

None of this requires new science. Open-source record-linkage tooling already ships the discipline: probabilistic linkage packages publish match weights estimated from data and select thresholds against labeled samples with explicit precision/recall trade-offs.\footnote{Splink, developed at the UK Ministry of Justice, estimates m/u parameters from data and publishes match weights \cite{linacre2022splink}; dedupe trains its probabilistic matcher on pairs labeled through active learning and makes the threshold trade-off explicit, documenting expected precision/recall against a scored sample, with the operating threshold supplied by the caller (\url{https://docs.dedupe.io} and \url{https://github.com/dedupeio/dedupe}, retrieved 2026-09-02).
Existence proofs in open-source software are one verification away; see the companion repository for the current list.} What is missing is the transfer of that discipline into agent-memory systems, which is this paper's thesis in miniature.

\FloatBarrier
\section{The Reported Benchmarks Do Not Catch It}
\label{sec:benchmarks}

A natural objection to the preceding findings is that end-to-end benchmarks would expose a memory system that merges or invalidates incorrectly. This section examines the instrument aimed most directly at the property, the knowledge-update subset of LongMemEval \cite{wu2025longmemeval}, and shows that it cannot distinguish correct invalidation from the degenerate policy of storing both values and ranking the newer one higher. As with the rest of this review, the observations come from reading the benchmark's grading code and the vendors' published documents at the retrieval dates given; the benchmark's official pipeline was not executed, and the one execution in this paper (Section~\ref{sec:baseline-run}) exercises its grader.

\subsection{What the knowledge-update subset measures}

The knowledge-update subset comprises 78 of LongMemEval's 500 questions. Each question has exactly two evidence sessions and targets a single slot: one session asserts a value, a later session supersedes it, and the question nominally asks ``what is it now''; in fact the subset mixes current-value questions with lookback questions that ask about the superseded value, a mix Section~\ref{sec:baseline-run} returns to. Grading is end-to-end question answering by an LLM judge, GPT-4o in the reference setup \cite{wu2025longmemeval}; LLM-as-judge protocols carry documented biases of their own \cite{zheng2023judging}. Nothing in the protocol inspects the store. Whether the system expired the earlier value, overwrote it, linked it, or simply retained it alongside the new one is not observed at any point in the evaluation.

\subsection{The grader accepts the superseded value by design}

The grading prompt makes the boundary explicit. For this category, alone among the answer-checked categories, the prompt replaces the usual instruction, ``if the response only contains a subset of the information required by the answer, answer no,'' with the opposite one:

\begin{quote}
``If the response contains some previous information along with an updated answer, the response should be considered as correct as long as the updated answer is the required answer.''
\end{quote}

\noindent The prompt was read in the grading code, not inferred from the paper.\footnote{\texttt{get\_anscheck\_prompt} in \texttt{src/evaluation/evaluate\_qa.py} of the LongMemEval repository, retrieved 2026-08-03 and re-verified 2026-09-01. For comparison, the standard template used for the session and multi-session categories instructs the opposite: ``If the response only contains a subset of the information required by the answer, answer no.'' The temporal-reasoning category keeps that instruction and adds a separate leniency clause for off-by-one day counts; knowledge update is the only answer-checked category that replaces the subset rule itself.} A response that carries the superseded value alongside the new one is therefore scored correct by design. It follows that a system that stores both facts and ranks the newer one higher is graded identically to correct invalidation whenever its response surfaces the updated value. Under this grader, ``store both and rank the newer first'' cannot be told apart from correctly expiring the old fact.

To be fair to the benchmark, this is not an oversight, and nothing is hidden: the acceptance rule is stated plainly in the prompt. LongMemEval measures answer production, whether the answering model, given what the memory system retrieves, produces the currently correct value. It does not claim to measure merge or invalidation correctness at the store level.\footnote{A companion analysis of which agent-memory properties have instruments and which do not, and of LLM-judge leniency patterns generally, is maintained at \url{https://mnemoverse.com/docs/research/evaluation/evaluating-agent-memory} and \url{https://mnemoverse.com/docs/research/evaluation/llm-as-judge-patterns}.} LoCoMo, the benchmark on which Mem0 reports its headline numbers, has no update or contradiction category at all.

The tension with Section~\ref{sec:background} is apparent, not real, and resolving it sharpens both. Dunn's index and Wikidata's ranks also store both records, and this paper holds them up as the accountable designs; the difference is that they record the relation between the records: an index records where an individual's records are filed, a rank records which statement is preferred and that deprecated means known-error rather than merely outdated. Naive store-both records no relation at all, so a downstream consumer cannot distinguish a superseded fact from a concurrent one, and this section's finding is precisely that the benchmark cannot see that difference either. The virtue is store-both with a recorded relation; the vice is store-both with nothing; and the missing artifact here and in MAC-2 is the same one, the record of what the system decided.

\subsection{The degenerate baseline, executed}
\label{sec:baseline-run}

Bagga and Baldwin's test costs nothing to run, so we ran it. This is the one execution in this paper, and Section~\ref{sec:method} scopes it: it exercises the benchmark's grader, not any memory system.

\textbf{Setup.} The 78 knowledge-update questions in LongMemEval's oracle setting, where each question comes with exactly its two evidence sessions. Two conditions per question, identical reader and grader. In \emph{invalidated}, the reader sees only the newer evidence session, simulating a store that expired the superseded fact by deleting it. In \emph{store-both}, the reader sees both sessions with the newer one first, the degenerate policy. The reader and the grader are both \texttt{gpt-4o-2024-08-06} at temperature 0; the grader prompt is the knowledge-update template quoted above, verbatim; both prompts live in \texttt{run.py} in the companion repository, which is released with per-question artifacts. Session dates were shown to the reader identically in both conditions: every session is prefixed with its date by the same rendering helper, and the question's date is appended in both. The store-both prompt therefore carries two dated session headers, an explicit ordering cue in addition to concatenation order; the reader does not reliably use it, and on one question answers in presentation order against the printed dates. One run, no retries.

\textbf{Result.} Invalidated scores 63/78 (80.8\%); store-both scores 61/78 (78.2\%). The paired picture is the point: 22 of 78 questions are discordant, 12 where only invalidated is correct and 10 where only store-both is correct (exact McNemar two-sided $p = 0.83$). The aggregate, however, is a cancellation, and annotating the 78 questions by what they ask shows it. On the 61 current-value questions, invalidated scores 59 and store-both 48, with the discordances 11:0 in invalidated's favor ($p = 0.0010$). On the 17 lookback questions, those asking for the superseded value, invalidated scores 4 and store-both 13, with the discordances 1:10 the other way ($p = 0.0117$). Two individually significant effects with opposite signs sum to a null; the per-question annotation is released alongside the answers.

\textbf{Both discordance directions have a mechanism, and the classes explain all 22 discordant questions.} Where store-both loses, the reader commits to the superseded value outright (asked where the sneakers are kept now, it answers with the old location), which the grader correctly rejects; carrying both facts changes the response distribution, not only the grading. Eleven of the twelve such questions are current-value; the twelfth is a grading false positive, a response that declines to answer, scored correct on a substring it shares with the gold answer. Where store-both wins, all ten questions are lookback (``what was your previous frequent flyer status,'' ``which gadget did you buy before the air fryer''), and the invalidated store cannot answer them, because deleting the superseded fact destroyed the evidence: deletion answers 3 of the 14 answerable lookback questions, and one of the three is the false positive above. The knowledge-update subset therefore mixes ``what is it now'' questions with lookback questions, and a store that implements invalidation as deletion is actively penalized on the latter.

\textbf{What this establishes.} The design-level claim of the previous subsection survives execution and gains a sharper shape. In aggregate the two policies produce scores the paired test cannot separate (exact McNemar two-sided $p = 0.83$ on 22 discordant pairs; at this sample even a 16:6 split would not reach $p < 0.05$), a failure to detect a difference, not a demonstration of equivalence: the paired difference is $+2.6$ points with a 95\% interval from $-9.2$ to $+14.3$ points, so the aggregate design detects only differences of roughly 17 points at conventional power. Stratified, the instrument does see the policies, significantly and in opposite directions on the two question types it mixes; reported as one number, the difference cancels. We also re-examined how often the lenient clause quoted in the previous subsection decided a grade: it was load-bearing in at most 1 of the 156 graded answers. Readers rarely volunteer the superseded value; they commit to one value, so the clause is nearly inert here, and the class mixing, not the leniency, produces the aggregate tie. The corollary stands with sharper edges: under this instrument, published as a single score, the degenerate policy costs nothing, since what it loses on current-value questions it regains on lookback questions; deletion-style invalidation wins the current-value stratum and is punished on the lookback stratum for destroying the evidence those questions need. Neither policy is what the record-linkage tradition would call correct handling. Recorded supersession, both facts kept with the relation between them written down (Section~\ref{sec:background}; MAC-2), would answer both strata and make the update auditable; the subset's single aggregate score is exactly the report that cannot prefer it. Scope: one run, our harness and reader prompt rather than the official ones, the oracle setting rather than full retrieval, a single reader and grader model, and small strata; the numbers are an existence demonstration, not a benchmark result.

\subsection{Vendor deltas are unreadable on this property}

The consequence is that published vendor deltas carry no information about collision handling. Two examples follow; all figures in this subsection are vendor self-reports.

Zep's own paper reports, on the LongMemEval knowledge-update subset (its Table~3), full-context 76.9 versus Zep 74.4 with gpt-4o-mini as the answering model, and full-context 78.2 versus Zep 83.3 with gpt-4o \cite{rasmussen2025zep}.\footnote{The four percentages are arithmetically consistent with the subset size: 60/78, 58/78, 61/78, and 65/78 reproduce 76.9, 74.4, 78.2, and 83.3 exactly.} The sign of the difference flips with a change to the answering model, a component that has nothing to do with how the store handled the collision. The flip is also small in absolute terms, two questions of 78 in one direction and four in the other, so sampling noise alone would suffice to produce it, a possible rather than demonstrated explanation; the point is what the benchmark can support, not that either configuration is worse.

Mem0, which reports its headline numbers on LoCoMo \cite{chhikara2025mem0}, attributes a gain of about 20 points on LoCoMo (71.4 to 91.6) and about 26 points on LongMemEval (67.8 to 93.4) not to a single change but to a bundle: removal of the UPDATE/DELETE conflict-resolution path, together with hybrid BM25 and entity-boost retrieval and entity linking. The pinned commit of Table~\ref{tab:pins} post-dates that migration, so the write path read in Section~\ref{sec:findings-mem0} is the post-removal one. Its currently published figures for the same algorithm are 92.5 and 94.4.\footnote{\url{https://docs.mem0.ai/migration/oss-v2-to-v3} and \url{https://docs.mem0.ai/core-concepts/memory-evaluation}, retrieved 2026-08-03.} The evaluation harness is open,\footnote{\url{https://github.com/mem0ai/memory-benchmarks}, retrieved 2026-08-03.} but among the sources reviewed here we found no third-party reproduction and no ablation isolating the effect of the removal alone. Neither Mem0's gain nor Zep's loss establishes whether either system handled store-level collisions correctly; the instrument cannot see that property.

\subsection{The missing habit}

The diagnostic that would have caught this is old. Bagga and Baldwin, evaluating cross-document coreference in 1998, scored the degenerate baseline against the metric before trusting the metric \cite{bagga1998}. On their corpus of 197 \emph{New York Times} articles containing 35 distinct individuals named John Smith, declaring all 35 to be one person scored 83\% precision at 100\% recall under the link-based MUC metric, and 23\% precision at the same recall under B-CUBED: over-merging was invisible to the first metric and catastrophic to the second. Their result licenses a test that costs nothing to run, stated here in a two-baseline form that is our extrapolation: score the all-one-cluster and all-singletons baselines against a candidate metric first, and reject the metric if either baseline scores well on the behavior the metric is supposed to punish. Applied to LongMemEval's knowledge-update subset, the store-both-and-rank-newer baseline is graded identically to correct invalidation whenever the response surfaces the updated value. By that test, the subset is not an instrument for invalidation correctness, whatever else it measures well.

\section{Where the Classical Literature Stops Helping}
\label{sec:limits}

The criteria in this paper are transplanted from a literature built for census files, bibliographic databases, and product catalogs. The transplant is only fair if its failures are stated with the same care as its requirements: several assumptions of the classical machinery do not hold in an agent-memory store, and each failure qualifies how the criteria apply. This section lists the points where the transfer breaks and what survives at each point. As throughout, claims about the six systems refer to the pinned commits and retrieval dates stated in the method section.

\paragraph{Trained matchers assume the entities were seen.}
In agent memory, the entities a matcher must resolve are generally not in its training set: user-specific names and facts arrive after the model is fixed. The WDC Products benchmark measures what this costs fine-tuned matchers \cite{peeters2024}. On the medium development set at 50\% corner cases, moving from seen to unseen entities, Ditto's F1 for the match class drops from 79.16 to 70.24 and R-SupCon's from 81.88 to 57.23 (their Table 3); the degradation is sharp and uneven across matchers.
This is a genuine argument for LLM zero-shot matching, the choice Graphiti makes at its deciding layer: a matcher fine-tuned on seen entities faces exactly this distribution shift.

\paragraph{String equality is a hard baseline to beat.}
In the OAEI 2023 Conference track (rar2-M3 evaluation) over conference-organization ontologies, the top-scoring system, GraphMatcher, reached F1 0.74 against a \texttt{StringEquiv} baseline of 0.53, about 21 F1 points above plain string equality; two participating systems scored below the baseline, TOMATO at 0.52 and PropMatch at 0.15.\footnote{\url{https://oaei.ontologymatching.org/2023/results/conference/}, retrieved 2026-08-03.} This is one year's snapshot of one track, not a trend line. A second caveat is task category: the OAEI Conference track aligns ontology classes and properties, not instance records, so the evidence comes from the adjacent schema-matching setting; we use it only for the limited point that sophisticated matchers can score below a string baseline, not as an instance-level entity-resolution result. Read against it, GraphRAG's removal of its distrusted entity-resolution step (Section~\ref{sec:findings-graphrag}) is defensible engineering: removing a resolver its maintainers do not trust is a reasonable response. The gap this paper documents is not the removal but the absence of a published measurement of what the removal cost.

\paragraph{Truth discovery assumes at least two independent sources.}
Truth-discovery methods estimate source reliability from cross-source agreement \cite{li2016survey}. In all six systems reviewed here, facts arrive on a single write stream. With one source there is no agreement to measure, and the machinery degenerates to believing the latest observation. We flag the status of this claim: it is an inference from the framework surveyed in \cite{li2016survey}, not a claim the survey makes. For the case of a single source reporting repeatedly about one object, the survey itself names selecting the up-to-date observation as ``a possible approach.''

\paragraph{Granularity is not contradiction.}
Knowledge Vault, a store of 1.6 billion triples, reported directly the failure of its preliminary mutual-exclusion experiments: ``We might have a fact that Obama was born in Honolulu, and another one stating he was born in Hawaii. These are not mutually exclusive, so the naive approach does not work'' \cite{dong2014}. Resolving contradictions before separating refinement from conflict is the wrong order of operations, and a write path whose only relation between colliding facts is contradiction has no place to put a refinement.

\paragraph{The classical update machinery assumes a key.}
Slowly changing dimensions key on a business key; Kafka log compaction keys on the message key; SQL:2011 temporal tables enforce \texttt{PRIMARY KEY \ldots\ WITHOUT OVERLAPS} \cite{kulkarni2012temporal}. Record linkage assumes no such key; that absence is precisely the problem the field was built for. Agent-memory writes sit on the keyless side of that line: ``Lives in Lisbon'' and ``moved to Berlin'' share no key, and valid time offers no fallback, because ``I moved to Berlin'' carries no date.

\paragraph{There is no clerk.}
The optimality result of Fellegi and Sunter is a statement about human labor: among decision rules achieving the same stipulated error rates, the likelihood-ratio rule minimizes the set of pairs deferred to clerical review \cite{fellegi1969}. An agent-memory system has no review team, so the abstain region does not become a work queue; it becomes latency, an interruption of the user, or a silent default. One measured point shows how low the human-review budget runs even in a large volunteer project: Wikidata's Primary Sources Tool logged about 90,000 review actions against more than 14 million uploaded statements, roughly 0.6\% \cite{tanon2016}; that is a snapshot of one tool's use, not a measured ceiling. A review budget of that order argues for recording the merge decision so that it can be revisited, not for staffing a queue.

Section~\ref{sec:findings} observed that Graphiti's entropy gate is a de facto abstain path deferring hard cases to an LLM. Put next to the absence of a clerk, that observation sharpens: the Fellegi--Sunter three-way structure has re-emerged independently, auto-link, defer, non-link, with the LLM playing the clerk and the economics inverted. Fellegi and Sunter minimized clerical volume at a fixed, stipulated error rate; these systems route the abstain region to a clerk of effectively unlimited volume and unpublished error rate. The optimization target flipped from minimizing the clerk's labor at known accuracy to maximizing the clerk's labor at unknown accuracy.

\paragraph{Early binding forecloses later merges.}
Every system reviewed here binds identity early, at or near write time. The incremental alternative has been measured. The temporal linkage of Li, Dong, Maurino, and Srivastava uses adjusted binding, which revisits linkage decisions as later records arrive; it outperformed baseline linkage by 15--27\% F-measure on the full patent data set and by 11--22\% on the partial one \cite{li2011}. That result carries a qualifier that streaming prose fails to meet: it was obtained in batch, on schematized data, so the numbers cannot be transplanted as expectations. Incremental record linkage proper, re-clustering as records arrive, was formalized by Gruenheid, Dong, and Srivastava \cite{gruenheid2014incremental}. The direction of the effect still bears on design: a wrong early merge does not merely lose information, it blocks later correct merges.

\paragraph{Cosine similarity is a weak instrument for an identity decision.}
Three results qualify the number these systems threshold. Contextualized token embeddings in BERT-class models are anisotropic, occupying a narrow cone that inflates baseline cosine between unrelated items \cite{ethayarajh2019}; that measurement is of those models, not of the reviewed systems' embedding models, and it enters here only as evidence that embedding geometry is not calibrated similarity. Cosine underestimates the similarity of high-frequency words \cite{zhou2022}. For common regularized linear models, cosine ``can yield arbitrary and therefore meaningless `similarities'{}'' \cite{steck2024}. Among the sources reviewed for this paper, we found no peer-reviewed precision/recall curve for embedding-cosine deduplication at any threshold. The hardcoded thresholds documented earlier therefore rest on an instrument with known distortions and no published operating point for this task.

\paragraph{A deployed counterexample that keeps the record.}
Wikidata retains conflicting statements rather than resolving them destructively: statements carry ranks (preferred, normal, deprecated), and the deprecated rank is reserved for statements known to include errors, as distinct from statements that are merely outdated.\footnote{\url{https://www.wikidata.org/wiki/Help:Ranking}, retrieved 2026-08-03.} Read-time conflict resolution is a named, exportable filter over ranks rather than a write-time deletion. Keeping the losing record at scale is therefore a practiced design, not a hypothetical one.

None of these qualifications supplies the missing measurements; they qualify how the classical criteria apply, not whether an error rate can be stated. They also excuse no system, including ours (Section~\ref{sec:mac-self}).

\section{Related Work}
\label{sec:related}

The literature this paper draws on falls into three groups, two of which are treated at length elsewhere in the paper. The classical record-linkage and entity-resolution line, from Dunn's 1946 design \cite{dunn1946} through the theory of Fellegi and Sunter \cite{fellegi1969} to the blocking survey of Papadakis et al. \cite{papadakis2020}, is the subject of Section~\ref{sec:background}. Evaluation instruments, principally LongMemEval \cite{wu2025longmemeval} and the cluster metrics of Bagga and Baldwin \cite{bagga1998}, are examined in Section~\ref{sec:benchmarks}. The remaining group is the systems' own papers: Zep/Graphiti \cite{rasmussen2025zep}, Mem0 \cite{chhikara2025mem0}, GraphRAG \cite{edge2024graphrag}, and, for Letta, its ancestor MemGPT \cite{packer2023memgpt} make four papers among the six systems. Of the three reference lists this review enumerated, Zep's, Mem0's, and MemGPT's, none cites any external published work from the entity-resolution, record-linkage, deduplication, or data-fusion literature (Section~\ref{sec:background}). We record it as an observation rather than a criticism; it helps explain why the classical techniques reappear in these systems without the reporting conventions that accompanied them.

Several adjacent bodies of literature frame this review. The survey line of entity resolution, from duplicate-record detection through book-length treatment and the tutorial literature \cite{elmagarmid2007,christen2012,getoor2012}, is the canonical entry point this paper's subjects do not cite. Data provenance and lineage \cite{buneman2001} is the foundation MAC-2 adapts: recording which records were fused, sufficiently to undo it, is our application of why- and where-provenance to merges. Data fusion gave the fate of the loser its taxonomy: Bleiholder and Naumann classify conflict-handling strategies into ignorance, avoidance, and resolution families \cite{bleiholder2009data}, and the delete-the-loser default of the reviewed systems is a resolution strategy adopted without that literature's premise that the strategy be chosen and stated. Belief revision is the natural home of recording the relation between colliding facts: the AGM framework makes the treatment of a superseded belief an explicit, axiomatized choice between revision and contraction \cite{alchourron1985logic}. Graphiti's \texttt{valid\_at}/\texttt{invalid\_at} pair is the valid-time device of the temporal-database literature \cite{jensen1999temporal}, prior art for storing supersession instead of overwriting; a full bitemporal model would add transaction time. The misuse of \texttt{owl:sameAs} in linked data \cite{halpin2010} documents erroneous identity links at web scale, in production, the raw material of the wrong-merge failure mode of Section~\ref{sec:intro}; the study measures the links themselves, not their downstream contamination. And the Fellegi--Sunter discipline is alive in shipping open-source linkage tooling (Section~\ref{sec:mac-protocol}), which makes its absence from agent-memory systems a transfer failure rather than a feasibility limit.

\section{Threats to Validity}

This paper is a dated source review, and its negative claims are only as strong as the reading behind them. We list the threats we consider material, in roughly decreasing order of how much they could change a conclusion.

\paragraph{No memory system was executed.}
Every finding derives from a static reading of source code at pinned commits, vendor documentation, and maintainer threads; no system was installed or run. In particular, code paths reported here as dead are dead under a caller search of the pinned source tree, and a static reading can miss invocation through dynamic dispatch, plugin registration, or downstream packages. Three findings carry this risk most directly: Graphiti's helper that preserves \texttt{duplicates} has zero callers and \texttt{filter\_existing\_duplicate\_of\_edges} is called only from a test; nothing in \texttt{letta/} calls Letta's \texttt{checkpoint\_block\_async} outside tests; and Mem0's \texttt{DEFAULT\_UPDATE\_MEMORY\_PROMPT} is reachable only from tests. If any of these paths is exercised by a mechanism the reading did not find, the corresponding conclusions (the merge record is computed and discarded; the default undo stack stays empty) weaken accordingly.

\paragraph{The one execution has its own limits.} The grading experiment of Section~\ref{sec:baseline-run} uses our harness and our reader prompt rather than the benchmark's official pipeline, the oracle setting rather than full-haystack retrieval, 78 questions, and a single run with one reader and one grader model. Reader and grader are the same model, so a shared interpretive prior between generator and judge is an unmeasured risk. The numbers are an existence demonstration about the grader, not a benchmark result about any system, and per-question artifacts are released for re-grading.

\paragraph{Single-reviewer readings.}
The Cognee and LangMem readings, and most of the GraphRAG findings, were made by a single reviewer and have not been independently corroborated. Where no maintainer thread or vendor document backs a claim about those systems, a misreading of the code would go undetected by this review's own process.

\paragraph{Closed platforms.}
Mem0 Platform, Zep Cloud, and Letta Cloud are hosted services whose server-side code was not available; they were read from client types and public documentation only. Platform-side behavior, for example Mem0's Temporal Reasoning feature, is not inspectable from source. Statements about these platforms are therefore statements about their public interfaces and documentation, and a hosted platform may implement, on the server side, accountability mechanisms its documentation does not describe.

\paragraph{A pinned repository can be superseded.} A dated reading of a pinned commit is only as representative as the repository it pins. Letta is the case in point: the repository we pinned on 2026-08-01 had been marked deprecated by its maintainers four weeks earlier, and the current implementation lives in a different repository with a different memory substrate. We learned this from the maintainers' response to our pre-submission notice, read the current repository as well, and report both readings (Section~\ref{sec:letta}). The other five pins were checked for the same condition on 2026-08-25; none carried a deprecation notice at its read date. The legacy Letta repository added a Prohibited-uses section on 2026-08-16 asking that the archived branch not be used for benchmarks or comparisons. Our reading predates that notice, is a source reading rather than a benchmark, labels every legacy finding as legacy, and reads the current implementation as well. We state this position here rather than only in a footnote. A reader should nonetheless treat every row of Table~\ref{tab:pins} as a statement about one commit of one repository, not about a product.

\paragraph{Fast-moving targets.}
All findings are pinned to the versions and commits in Table~\ref{tab:pins}. These projects release frequently. Any individual finding may be invalidated by a later release, and the tables in this paper should be read as a description of those commits, not as a standing description of the projects.

\paragraph{Older primaries.}
The five older primaries were all read in full from open, authorized copies (Section~\ref{sec:method-depth}); the residual risk there is the ordinary one of misreading a text, not of relying on secondary restatements.

\paragraph{Anecdotal inputs.}
Two GitHub artifacts used in this review are anecdotal. graphiti\#1101\footnote{\url{https://github.com/getzep/graphiti/issues/1101}, opened 2025-12-10, no maintainer response; retrieved 2026-08-03.} is a single unconfirmed user report of a paraphrase classified as contradicting news. graphiti\#1666\footnote{\url{https://github.com/getzep/graphiti/issues/1666}, filed 2026-07-18; retrieved 2026-08-03.} is a user-run evaluation totaling 15 LLM calls (five cases, three replicates); it is not a benchmark of Graphiti as a whole. Neither artifact supports a rate estimate, and neither is used as one: both serve only to describe a mechanism, a false split escalating into an invalidation in the first, duplicate detection holding while contradiction detection fails in the second.

\paragraph{Vendor benchmark numbers.}
Every benchmark delta quoted from a vendor in this paper, including Mem0's reported LoCoMo and LongMemEval gains and the LongMemEval table in the Zep paper, is a vendor self-report. No third-party reproduction, and no ablation isolating the removal of conflict resolution, was found among the sources reviewed.

\paragraph{Selection.}
Six systems are not the population of agent-memory systems, and no claim is made that they are a representative sample of it. The negative findings are scoped to these six systems at the pinned commits and to the sources named. They do not generalize beyond that set: a system outside this review may already publish an error rate at its threshold or keep a reversible merge record. The falsifiable claim in this paper is an invitation to name such a system, not an assertion that none exists.

\paragraph{Reference enumeration.}
The claim that the Zep paper's 28 references \cite{rasmussen2025zep}, the Mem0 paper's references \cite{chhikara2025mem0}, and the MemGPT paper's 35 references \cite{packer2023memgpt} contain zero entries on entity resolution, record linkage, deduplication, or data fusion is a count performed during this review, not a statement made by either vendor. The count is independently checkable against the published reference lists, and a reasonable disagreement over how to classify a borderline entry could change it.

\paragraph{Author affiliation.}
This review is written from within a vendor whose system competes with the systems reviewed. Mnemoverse's documented lifecycle names a \texttt{consolidate} step that merges similar memories into prototypes; Mnemoverse publishes no false-merge rate for that step and no merge record that would make a wrong merge reversible, so it fails the same criteria this paper applies to the six systems. No Mnemoverse benchmark numbers appear anywhere in this paper. The disclosure reduces, but does not remove, the conflict of interest, and readers should weigh the negative findings with that affiliation in mind.

\section{Conclusion: The Falsifiable Challenge}
\label{sec:challenge}

The central negative of this review is stated so that a single counterexample overturns it. Name one agent-memory system, installable or purchasable today at a version that can be pinned, that publishes a false-merge or false-split rate at its operating threshold; or one that can reconstruct, from its own store, which two records were fused and undo that merge; or one hosted platform whose public documentation states such a rate. Any of the three refutes the thesis for that system, and we would count that refutation as a good outcome.

The bar is close enough that partial artifacts already exist among the systems reviewed. Letta's legacy server ships a \texttt{BlockHistory} table built for undo and redo, storing full value snapshots with sequence numbers, but nothing in the package calls its checkpoint routine outside tests; letta-code keeps every memory state in git and instructs its defragmentation agent to report the merges it makes, but only into a conversation, never into the store; and what either would recover is overwrites rather than merges, since Letta's write path makes no identity decision. Graphiti computes the map of resolved duplicates during ingestion and discards it: the one helper that preserves duplicate pairs has zero callers, nothing in \texttt{graphiti\_core} creates an \texttt{IS\_DUPLICATE\_OF} edge at the pin, and the losing node is never persisted. For three months of 2025, released versions did persist a version of that edge, and the challenge's wording admits them: \texttt{graphiti-core==0.12.2} is installable and pinnable today. Read at the release tags, it fails the clause on every component: the edge linked two surviving records rather than the fused pair, carried no score and no loser, had no reader, and no undo existed, so even the release that shipped the record could not point at the merge (Section~\ref{sec:findings-graphiti}). The distance between these artifacts and an accountable merge is short, which is one reason to expect that the challenge can be answered.

We invite responses in citable form: code at a pinned commit, a documentation page with a retrieval date, or a published measurement. The companion repository (Section~\ref{sec:method-repo}) accepts corrections as dated entries; a validated counterexample will be recorded there with the date received and reflected in any revision of this paper.

For completeness: Mnemoverse currently fails this challenge on all three criteria (Section~\ref{sec:mac-self}), and answering it has begun in our own store. As of this writing, the hosted service's public API specification documents supersession chains: every revision of a record is reachable by supersession links, and one endpoint returns the whole chain from any revision.\footnote{\url{https://core.mnemoverse.com/openapi.json}, retrieved 2026-09-02: \texttt{GET /api/v1/memory/atoms/\{atom\_id\}/chain}, described in the specification as ``every revision reachable from this one by supersession links,'' and the \texttt{include\_history} read parameter.} That is the recorded-supersession artifact of Section~\ref{sec:benchmarks} applied to updates, not yet a merge record: the consolidation gate remains switched off and unmeasured, so the failures stand as printed. We intend to ship the remaining stages, a persisted merge record for the consolidation gate and a published error rate at its threshold, and each will be recorded in the companion repository under the same rules as any other response.

\section*{Acknowledgments and Disclosures}

\textbf{Competing interests.} The lead author is the founder of Mnemoverse.AI, and both authors work there, which develops a persistent-memory system for AI agents; the six systems reviewed here are its competitors or adjacent projects. The paper is structured to reduce this conflict rather than to ask for the reader's trust: no reviewed system was executed, and the one execution (Section~\ref{sec:baseline-run}) measures the benchmark's grader rather than any reviewed system, so no measurement setup could favor any side; every claim about a reviewed system carries a pinned version and a dated source that the reader can check; the Merge Accountability Criteria are applied to Mnemoverse itself, which fails all three (Section~\ref{sec:mac-self}); and no Mnemoverse benchmark number appears anywhere in the paper.

\textbf{Use of LLM tooling.} LLM tooling was used throughout the source reading, verification, and drafting of this paper; every claim was checked by the authors against the pinned sources, and the excerpts and reading log in the companion repository record what was read and when.

\textbf{Reproducibility.} The companion repository (Section~\ref{sec:method-repo}) contains the systems table with versions and commit hashes, the code excerpts with file and line references, the MAC rubric in machine-readable form, and the dated reading log. Corrections are accepted as dated entries.

\bibliographystyle{plainnat}
\bibliography{references}

\begin{thebibliography}{39}
\providecommand{\natexlab}[1]{#1}
\providecommand{\url}[1]{\texttt{#1}}
\expandafter\ifx\csname urlstyle\endcsname\relax
  \providecommand{\doi}[1]{doi: #1}\else
  \providecommand{\doi}{doi: \begingroup \urlstyle{rm}\Url}\fi

\bibitem[Alchourr{\'o}n et~al.(1985)Alchourr{\'o}n, G{\"a}rdenfors, and Makinson]{alchourron1985logic}
Carlos~E. Alchourr{\'o}n, Peter G{\"a}rdenfors, and David Makinson.
\newblock On the logic of theory change: Partial meet contraction and revision functions.
\newblock \emph{The Journal of Symbolic Logic}, 50\penalty0 (2):\penalty0 510--530, 1985.
\newblock \doi{10.2307/2274239}.

\bibitem[Bagga and Baldwin(1998)]{bagga1998}
Amit Bagga and Breck Baldwin.
\newblock Entity-based cross-document coreferencing using the vector space model.
\newblock In \emph{Proceedings of the 36th Annual Meeting of the Association for Computational Linguistics and 17th International Conference on Computational Linguistics (COLING-ACL)}, 1998.
\newblock \doi{10.3115/980845.980859}.

\bibitem[Benjelloun et~al.(2009)Benjelloun, Garcia-Molina, Menestrina, Su, Whang, and Widom]{benjelloun2009}
Omar Benjelloun, Hector Garcia-Molina, David Menestrina, Qi~Su, Steven~Euijong Whang, and Jennifer Widom.
\newblock Swoosh: A generic approach to entity resolution.
\newblock \emph{The VLDB Journal}, 18\penalty0 (1):\penalty0 255--276, 2009.
\newblock \doi{10.1007/s00778-008-0098-x}.

\bibitem[Bleiholder and Naumann(2009)]{bleiholder2009data}
Jens Bleiholder and Felix Naumann.
\newblock Data fusion.
\newblock \emph{ACM Computing Surveys}, 41\penalty0 (1):\penalty0 1--41, 2009.
\newblock \doi{10.1145/1456650.1456651}.

\bibitem[Broder(1997)]{broder1997}
Andrei~Z. Broder.
\newblock On the resemblance and containment of documents.
\newblock In \emph{Proceedings of Compression and Complexity of Sequences (SEQUENCES)}. IEEE, 1997.
\newblock \doi{10.1109/SEQUEN.1997.666900}.

\bibitem[Broder et~al.(1997)Broder, Glassman, Manasse, and Zweig]{broder1997syntactic}
Andrei~Z. Broder, Steven~C. Glassman, Mark~S. Manasse, and Geoffrey Zweig.
\newblock Syntactic clustering of the web.
\newblock \emph{Computer Networks and ISDN Systems}, 29\penalty0 (8-13):\penalty0 1157--1166, 1997.
\newblock \doi{10.1016/S0169-7552(97)00031-7}.

\bibitem[Buneman et~al.(2001)Buneman, Khanna, and Tan]{buneman2001}
Peter Buneman, Sanjeev Khanna, and Wang-Chiew Tan.
\newblock Why and where: A characterization of data provenance.
\newblock In \emph{Proceedings of the International Conference on Database Theory (ICDT)}, 2001.
\newblock \doi{10.1007/3-540-44503-X_20}.

\bibitem[Charikar(2002)]{charikar2002}
Moses~S. Charikar.
\newblock Similarity estimation techniques from rounding algorithms.
\newblock In \emph{Proceedings of the Annual ACM Symposium on Theory of Computing (STOC)}, 2002.
\newblock \doi{10.1145/509907.509965}.

\bibitem[Chhikara et~al.(2025)Chhikara, Khant, Aryan, Singh, and Yadav]{chhikara2025mem0}
Prateek Chhikara, Dev Khant, Saket Aryan, Taranjeet Singh, and Deshraj Yadav.
\newblock {Mem0}: Building production-ready {AI} agents with scalable long-term memory.
\newblock In \emph{ECAI 2025: 28th European Conference on Artificial Intelligence}, 2025.
\newblock \doi{10.3233/FAIA251160}.
\newblock URL \url{https://doi.org/10.3233/FAIA251160}.
\newblock Also arXiv:2504.19413.

\bibitem[Christen(2012)]{christen2012}
Peter Christen.
\newblock \emph{Data Matching: Concepts and Techniques for Record Linkage, Entity Resolution, and Duplicate Detection}.
\newblock Springer, 2012.
\newblock \doi{10.1007/978-3-642-31164-2}.

\bibitem[Dong et~al.(2014)Dong, Gabrilovich, Heitz, Horn, Lao, Murphy, Strohmann, Sun, and Zhang]{dong2014}
Xin~Luna Dong, Evgeniy Gabrilovich, Geremy Heitz, Wilko Horn, Ni~Lao, Kevin Murphy, Thomas Strohmann, Shaohua Sun, and Wei Zhang.
\newblock Knowledge vault: A web-scale approach to probabilistic knowledge fusion.
\newblock In \emph{Proceedings of the 20th ACM SIGKDD International Conference on Knowledge Discovery and Data Mining (KDD)}, pages 601--610, 2014.
\newblock \doi{10.1145/2623330.2623623}.

\bibitem[Dunn(1946)]{dunn1946}
Halbert~L. Dunn.
\newblock Record linkage.
\newblock \emph{American Journal of Public Health}, 36\penalty0 (12), 1946.
\newblock \doi{10.2105/AJPH.36.12.1412}.

\bibitem[Edge et~al.(2024)Edge, Trinh, Cheng, Bradley, Chao, Mody, Truitt, Metropolitansky, Ness, and Larson]{edge2024graphrag}
Darren Edge, Ha~Trinh, Newman Cheng, Joshua Bradley, Alex Chao, Apurva Mody, Steven Truitt, Dasha Metropolitansky, Robert~Osazuwa Ness, and Jonathan Larson.
\newblock From local to global: A graph {RAG} approach to query-focused summarization, 2024.
\newblock URL \url{https://arxiv.org/abs/2404.16130}.

\bibitem[Elmagarmid et~al.(2007)Elmagarmid, Ipeirotis, and Verykios]{elmagarmid2007}
Ahmed~K. Elmagarmid, Panagiotis~G. Ipeirotis, and Vassilios~S. Verykios.
\newblock Duplicate record detection: A survey.
\newblock \emph{IEEE Transactions on Knowledge and Data Engineering}, 19\penalty0 (1), 2007.
\newblock \doi{10.1109/TKDE.2007.250581}.

\bibitem[Ethayarajh(2019)]{ethayarajh2019}
Kawin Ethayarajh.
\newblock How contextual are contextualized word representations? {C}omparing the geometry of {BERT}, {ELMo}, and {GPT-2} embeddings.
\newblock In \emph{Proceedings of the 2019 Conference on Empirical Methods in Natural Language Processing and the 9th International Joint Conference on Natural Language Processing (EMNLP-IJCNLP)}, 2019.
\newblock URL \url{https://aclanthology.org/D19-1006/}.

\bibitem[Fellegi and Sunter(1969)]{fellegi1969}
Ivan~P. Fellegi and Alan~B. Sunter.
\newblock A theory for record linkage.
\newblock \emph{Journal of the American Statistical Association}, 64\penalty0 (328), 1969.
\newblock \doi{10.1080/01621459.1969.10501049}.

\bibitem[Getoor and Machanavajjhala(2012)]{getoor2012}
Lise Getoor and Ashwin Machanavajjhala.
\newblock Entity resolution: Theory, practice \& open challenges.
\newblock \emph{Proceedings of the VLDB Endowment}, 5\penalty0 (12), 2012.
\newblock \doi{10.14778/2367502.2367564}.

\bibitem[Gruenheid et~al.(2014)Gruenheid, Dong, and Srivastava]{gruenheid2014incremental}
Anja Gruenheid, Xin~Luna Dong, and Divesh Srivastava.
\newblock Incremental record linkage.
\newblock \emph{Proceedings of the VLDB Endowment}, 7\penalty0 (9):\penalty0 697--708, 2014.
\newblock \doi{10.14778/2732939.2732943}.

\bibitem[Halpin et~al.(2010)Halpin, Hayes, McCusker, McGuinness, and Thompson]{halpin2010}
Harry Halpin, Patrick~J. Hayes, Jamie~P. McCusker, Deborah~L. McGuinness, and Henry~S. Thompson.
\newblock When {owl:sameAs} isn't the same: An analysis of identity in linked data.
\newblock In \emph{Proceedings of the International Semantic Web Conference (ISWC)}, 2010.
\newblock \doi{10.1007/978-3-642-17746-0_20}.

\bibitem[Hern{\'a}ndez and Stolfo(1995)]{hernandez1995}
Mauricio~A. Hern{\'a}ndez and Salvatore~J. Stolfo.
\newblock The merge/purge problem for large databases.
\newblock In \emph{Proceedings of the ACM SIGMOD International Conference on Management of Data}, 1995.
\newblock \doi{10.1145/223784.223807}.

\bibitem[Jensen and Snodgrass(1999)]{jensen1999temporal}
Christian~S. Jensen and Richard~T. Snodgrass.
\newblock Temporal data management.
\newblock \emph{IEEE Transactions on Knowledge and Data Engineering}, 11\penalty0 (1):\penalty0 36--44, 1999.
\newblock \doi{10.1109/69.755613}.

\bibitem[Kulkarni and Michels(2012)]{kulkarni2012temporal}
Krishna Kulkarni and Jan-Eike Michels.
\newblock Temporal features in {SQL:2011}.
\newblock \emph{ACM SIGMOD Record}, 41\penalty0 (3):\penalty0 34--43, 2012.
\newblock \doi{10.1145/2380776.2380786}.

\bibitem[Li et~al.(2011)Li, Dong, Maurino, and Srivastava]{li2011}
Pei Li, Xin~Luna Dong, Andrea Maurino, and Divesh Srivastava.
\newblock Linking temporal records.
\newblock \emph{Proceedings of the VLDB Endowment}, 4\penalty0 (11), 2011.
\newblock URL \url{https://www.vldb.org/pvldb/vol4/p956-li.pdf}.

\bibitem[Li et~al.(2016)Li, Gao, Meng, Li, Su, Zhao, Fan, and Han]{li2016survey}
Yaliang Li, Jing Gao, Chuishi Meng, Qi~Li, Lu~Su, Bo~Zhao, Wei Fan, and Jiawei Han.
\newblock A survey on truth discovery.
\newblock \emph{ACM SIGKDD Explorations Newsletter}, 17\penalty0 (2), 2016.
\newblock \doi{10.1145/2897350.2897352}.

\bibitem[Linacre et~al.(2022)Linacre, Lindsay, Manassis, Slade, and Hepworth]{linacre2022splink}
Robin Linacre, Sam Lindsay, Theodore Manassis, Zoe Slade, and Tom Hepworth.
\newblock Splink: Free software for probabilistic record linkage at scale.
\newblock \emph{International Journal of Population Data Science}, 7\penalty0 (3), 2022.
\newblock \doi{10.23889/ijpds.v7i3.1794}.

\bibitem[Manku et~al.(2007)Manku, Jain, and {Das Sarma}]{manku2007}
Gurmeet~Singh Manku, Arvind Jain, and Anish {Das Sarma}.
\newblock Detecting near-duplicates for web crawling.
\newblock In \emph{Proceedings of the 16th International Conference on World Wide Web (WWW)}, 2007.
\newblock \doi{10.1145/1242572.1242592}.
\newblock URL \url{https://research.google/pubs/detecting-near-duplicates-for-web-crawling/}.

\bibitem[McCallum et~al.(2000)McCallum, Nigam, and Ungar]{mccallum2000}
Andrew McCallum, Kamal Nigam, and Lyle~H. Ungar.
\newblock Efficient clustering of high-dimensional data sets with application to reference matching.
\newblock In \emph{Proceedings of the ACM SIGKDD International Conference on Knowledge Discovery and Data Mining (KDD)}, 2000.
\newblock \doi{10.1145/347090.347123}.

\bibitem[Menestrina et~al.(2010)Menestrina, Whang, and Garcia-Molina]{menestrina2010}
David Menestrina, Steven~Euijong Whang, and Hector Garcia-Molina.
\newblock Evaluating entity resolution results.
\newblock \emph{Proceedings of the VLDB Endowment}, 3\penalty0 (1), 2010.
\newblock \doi{10.14778/1920841.1920871}.

\bibitem[Newcombe et~al.(1959)Newcombe, Kennedy, Axford, and James]{newcombe1959}
H.~B. Newcombe, J.~M. Kennedy, S.~J. Axford, and A.~P. James.
\newblock Automatic linkage of vital records.
\newblock \emph{Science}, 130\penalty0 (3381), 1959.
\newblock \doi{10.1126/science.130.3381.954}.

\bibitem[Packer et~al.(2023)Packer, Wooders, Lin, Fang, Patil, Stoica, and Gonzalez]{packer2023memgpt}
Charles Packer, Sarah Wooders, Kevin Lin, Vivian Fang, Shishir~G. Patil, Ion Stoica, and Joseph~E. Gonzalez.
\newblock Memgpt: Towards llms as operating systems, 2023.
\newblock arXiv:2310.08560; reference list (35 entries) checked 2026-09-01.

\bibitem[Papadakis et~al.(2020)Papadakis, Skoutas, Thanos, and Palpanas]{papadakis2020}
George Papadakis, Dimitrios Skoutas, Emmanouil Thanos, and Themis Palpanas.
\newblock Blocking and filtering techniques for entity resolution: A survey.
\newblock \emph{ACM Computing Surveys}, 53\penalty0 (2), 2020.
\newblock \doi{10.1145/3377455}.

\bibitem[Peeters et~al.(2024)Peeters, Der, and Bizer]{peeters2024}
Ralph Peeters, Reng~Chiz Der, and Christian Bizer.
\newblock {WDC} products: A multi-dimensional entity matching benchmark.
\newblock In \emph{Proceedings of the International Conference on Extending Database Technology (EDBT)}, 2024.
\newblock URL \url{https://arxiv.org/abs/2301.09521}.
\newblock arXiv:2301.09521.

\bibitem[{Pellissier Tanon} et~al.(2016){Pellissier Tanon}, Vrande{\v{c}}i{\'{c}}, Schaffert, Steiner, and Pintscher]{tanon2016}
Thomas {Pellissier Tanon}, Denny Vrande{\v{c}}i{\'{c}}, Sebastian Schaffert, Thomas Steiner, and Lydia Pintscher.
\newblock From {Freebase} to {Wikidata}: The great migration.
\newblock In \emph{Proceedings of the 25th International Conference on World Wide Web (WWW)}, pages 1419--1428, 2016.
\newblock \doi{10.1145/2872427.2874809}.

\bibitem[Rasmussen et~al.(2025)Rasmussen, Paliychuk, Beauvais, Ryan, and Chalef]{rasmussen2025zep}
Preston Rasmussen, Pavlo Paliychuk, Travis Beauvais, Jack Ryan, and Daniel Chalef.
\newblock Zep: A temporal knowledge graph architecture for agent memory, 2025.
\newblock URL \url{https://arxiv.org/abs/2501.13956}.
\newblock arXiv:2501.13956v1, January 2025.

\bibitem[Steck et~al.(2024)Steck, Ekanadham, and Kallus]{steck2024}
Harald Steck, Chaitanya Ekanadham, and Nathan Kallus.
\newblock Is cosine-similarity of embeddings really about similarity?
\newblock In \emph{Companion Proceedings of the ACM Web Conference 2024 (WWW Companion)}, 2024.
\newblock \doi{10.1145/3589335.3651526}.
\newblock URL \url{https://arxiv.org/abs/2403.05440}.
\newblock arXiv:2403.05440.

\bibitem[Winkler and Thibaudeau(1991)]{winkler1991}
William~E. Winkler and Yves Thibaudeau.
\newblock An application of the {Fellegi-Sunter} model of record linkage to the 1990 {U.S.} decennial census.
\newblock Technical Report Statistical Research Report RR91-9, U.S. Census Bureau, 1991.
\newblock URL \url{https://www.census.gov/content/dam/Census/library/working-papers/1991/adrm/rr91-9.pdf}.

\bibitem[Wu et~al.(2025)Wu, Wang, Yu, Zhang, Chang, and Yu]{wu2025longmemeval}
Di~Wu, Hongwei Wang, Wenhao Yu, Yuwei Zhang, Kai-Wei Chang, and Dong Yu.
\newblock {LongMemEval}: Benchmarking chat assistants on long-term interactive memory.
\newblock In \emph{The Thirteenth International Conference on Learning Representations (ICLR)}, 2025.
\newblock URL \url{https://arxiv.org/abs/2410.10813}.
\newblock arXiv:2410.10813.

\bibitem[Zheng et~al.(2023)Zheng, Chiang, Sheng, Zhuang, Wu, Zhuang, Lin, Li, Li, Xing, Zhang, Gonzalez, and Stoica]{zheng2023judging}
Lianmin Zheng, Wei-Lin Chiang, Ying Sheng, Siyuan Zhuang, Zhanghao Wu, Yonghao Zhuang, Zi~Lin, Zhuohan Li, Dacheng Li, Eric Xing, Hao Zhang, Joseph~E. Gonzalez, and Ion Stoica.
\newblock Judging {LLM}-as-a-judge with {MT-Bench} and {Chatbot Arena}.
\newblock \emph{arXiv preprint arXiv:2306.05685}, 2023.

\bibitem[Zhou et~al.(2022)Zhou, Ethayarajh, Card, and Jurafsky]{zhou2022}
Kaitlyn Zhou, Kawin Ethayarajh, Dallas Card, and Dan Jurafsky.
\newblock Problems with cosine as a measure of embedding similarity for high frequency words.
\newblock In \emph{Proceedings of the 60th Annual Meeting of the Association for Computational Linguistics (Volume 2: Short Papers)}, 2022.
\newblock URL \url{https://aclanthology.org/2022.acl-short.45/}.

\end{thebibliography}

\end{document}